\documentclass[10pt,onecolumn,superscriptaddress,nofootinbib,
floatfix,longbibliography,showkeys]{revtex4-2}

\usepackage{amsmath,amssymb,bm}
\usepackage{graphicx}
\usepackage{booktabs}
\usepackage{siunitx}
\usepackage{xcolor}
\usepackage{hyperref}
\usepackage{orcidlink}
\hypersetup{hidelinks}
\graphicspath{{figures/}}

\newcommand{\bk}{\bm{k}}

\begin{document}

\title{N\'eel-Controlled Interfacial Spin Chemistry in Altermagnetic Hematite}

\author{Sahar Izadi Vishkayi\orcidlink{0000-0002-0314-1007}}
\affiliation{International Research Centre MagTop, Institute of Physics, Polish Academy of Sciences, Aleja Lotnik\'ow 32/46, PL-02668 Warsaw, Poland}

\author{Carmine Autieri\orcidlink{0000-0002-5008-8165}}
\email{autieri@magtop.ifpan.edu.pl}
\affiliation{International Research Centre MagTop, Institute of Physics, Polish Academy of Sciences, Aleja Lotnik\'ow 32/46, PL-02668 Warsaw, Poland}

\author{Meysam Bagheri Tagani\orcidlink{0000-0001-7065-3195}}
\email{mtagani@magtop.ifpan.edu.pl}
\affiliation{Department of Physics, University of Guilan, P. O. Box 41335-1914, Rasht, Iran}
\affiliation{International Research Centre MagTop, Institute of Physics, Polish Academy of Sciences, Aleja Lotnik\'ow 32/46, PL-02668 Warsaw, Poland}

\date{\today}

\begin{abstract}
Altermagnets offer a platform for spin functionality without 
macroscopic magnetization, yet translating their momentum-dependent 
spin textures into chemically accessible degrees of freedom remains 
challenging. Here, first-principles calculations and symmetry 
analysis establish facet-selective interfacial spin chemistry in 
altermagnetic hematite ($\alpha$-Fe$_2$O$_3$). A chemistry-weighted 
projection descriptor identifies the R-cut as the most favorable 
of four investigated orientations for preserving chemically 
relevant altermagnetic spin sectors. The resulting surface hosts 
opposite local spin polarizations of approximately $\pm55.5\%$ 
despite nearly vanishing net spectral polarization. At an identical adsorption geometry, N\'eel reversal switches
the oxygen adsorbate moment from approximately $-0.32$ to
$+0.32~\mu_{\rm B}$ while maintaining negligible total
magnetization. Opposite local spin 
polarization persists across OH$^*$, O$^*$, and OOH$^*$ 
intermediates at chemically matched partner sites, despite their 
similar reaction free-energy landscapes. A symmetry-constrained 
chemisorption model rationalizes the distinction between 
domain-odd adsorbate spin polarization and domain-even equilibrium 
energetics. These findings connect bulk altermagnetic electronic 
structure to local chemical functionality, introduce a 
facet-selection strategy for compensated magnetic interfaces, 
and identify reactive adsorbates as potential chemical probes 
of N\'eel order.
\end{abstract}

\maketitle

\section{Introduction}

Altermagnets have emerged as a class of functional magnetic
materials that combine compensated magnetic order with
momentum-dependent spin splitting in the absence of
spin--orbit coupling
\cite{GonzalezHernandez2021,Smejkal2022,Fender2025,
Song2025,Jungwirth2026}.
The interplay between crystal symmetry and collinear
magnetic order enables spin-dependent electronic phenomena
without requiring a macroscopic magnetization.
Experimental advances in spin-resolved spectroscopy and
magnetic-domain imaging have established characteristic
signatures of altermagnetism and opened new possibilities
for exploiting the N\'eel order as a functional degree of
freedom \cite{Krempasky2024,Amin2024}.
While the implications of altermagnetism for electronic,
optical, and spin-transport phenomena are increasingly
recognized, its consequences for interfacial chemistry
remain comparatively unexplored. In particular, it is
unclear how a momentum-dependent bulk spin texture can
guide the realization of chemically accessible spin
polarization at a material surface.

Spin provides an additional degree of freedom in surface
chemistry through its influence on electronic hybridization,
chemical bonding, and reaction pathways
\cite{Cao2023,Liu2026}.
Recent spin-resolved experiments have directly demonstrated
the dependence of hydrogen adsorption and abstraction on
the relative spin orientation of the incident atom and
the magnetic surface \cite{ueta2026controlling}.
Spin polarization has also been explored as a means of
regulating electrocatalytic reactions through ferromagnetic
catalysts, external magnetic fields, and spin-engineered
heterostructures \cite{Ren2021,Yu2025,Jang2026}.
However, magnetic fields and net magnetization can introduce
additional contributions associated with mass transport,
domain configurations, and interfacial processes, complicating
the identification of microscopic spin-dependent mechanisms
\cite{Yu2025}.
Compensated magnetic materials offer a complementary
platform in which local spin-dependent interactions can
be investigated without relying on a substantial
macroscopic magnetization.

The extension of altermagnetism from bulk crystals to
surfaces introduces an important materials-design question.
Recent symmetry analyses have established that surface
termination can preserve bulk altermagnetic characteristics
or generate altermagnetism through the reduction of
crystal symmetry \cite{Hu2026,Lange2026}.
For chemical applications, however, symmetry-allowed spin
splitting alone is insufficient: the relevant electronic
states must also possess suitable orbital character and
spatial weight at the adsorption site.
The crystallographic orientation can therefore influence
how the momentum-dependent bulk spin texture is projected
onto the surface and made accessible to local chemical
interactions.
Recent experiments on RuO$_2$ heterostructures have
suggested a connection between magnetic-domain ordering
and oxygen evolution activity \cite{Meng2026}, although
the intrinsic magnetic ground state of stoichiometric
RuO$_2$ remains debated
\cite{Kessler2024,LiuRuO22024}.
These developments motivate the investigation of
interfacial spin chemistry in materials with independently
established altermagnetic order.

Hematite ($\alpha$-Fe$_2$O$_3$) provides a particularly
suitable platform for addressing this problem because
it combines altermagnetic electronic structure with
well-characterized surface chemistry and technological
relevance to water oxidation.
Its nonrelativistic $g$-wave spin splitting originates
from the interplay between its magnetic order and
crystal symmetry \cite{Verbeek2024}.
Experimental studies have identified altermagnetic
signatures in hematite through X-ray magnetic circular
dichroism, anomalous Hall transport, chiral magnon splitting,
and the magneto-optical Kerr effect
\cite{GalindezRuales2025,Sun2025,Pan2026}.
Its low-index surfaces and oxygen evolution reaction
(OER) intermediates have also been extensively investigated
\cite{Kraushofer2018,Stirner2018,Mesa2020,Xu2024,
Awulachew2025,Zhang2016}.
In particular, oxygen-containing intermediates provide
chemically distinct local environments through which
the coupling between magnetic order and chemical bonding
can be examined.
Furthermore, the Morin transition separates a compensated
easy-axis phase from a canted easy-plane phase with weak
ferromagnetism \cite{Ozdemir2008,Lebrun2018}, making
hematite an attractive system for distinguishing
altermagnetic effects from contributions associated
with a net magnetic moment.

Previous studies have demonstrated that magnetic
configurations can influence molecular oxygen adsorption
on hematite and have examined the role of spin order
at hydrated hematite interfaces
\cite{Elsayed2025,SongInterface2026}.
Nevertheless, a microscopic framework connecting the
chemically relevant bulk altermagnetic texture,
crystallographic facet selection, and the spin character
of individual reaction intermediates is still lacking.
In particular, two questions arise: can a surface
retain strong local spin polarization while its signed
spectral polarization nearly cancels, and can this
local spin information survive chemical bond formation?
A related fundamental question is whether reversing
the magnetic order necessarily changes the equilibrium
chemical energetics, or whether the adsorbate spin
can be reversed independently of the corresponding
energy landscape.
Addressing these questions requires distinguishing the
consequences of bulk altermagnetic electronic structure
from those of local magnetic exchange, as well as
separating same-site magnetic reversal from comparisons
between spatially distinct adsorption sites.

Here, combining first-principles calculations with
symmetry analysis, we establish a facet-selective route
to N\'eel-controlled interfacial spin chemistry in
altermagnetic hematite.
A chemistry-weighted projection descriptor identifies
the $(01\bar{1}2)$ R-cut as the leading candidate among
four investigated orientations for preserving chemically
relevant bulk altermagnetic spin sectors.
The selected surface exhibits strong, compensating
local spin polarizations that are transferred to
chemically bound oxygen species.
At a fixed adsorption site and identical atomic geometry,
reversal of the N\'eel domain reverses the spin
polarization of the O$^*$ intermediate while the
slab--adsorbate system remains nearly magnetically
compensated.
Opposite adsorbate spin polarizations are further
identified for OH$^*$, O$^*$, and OOH$^*$ at chemically
matched partner sites, despite their similar OER
free-energy landscapes.
A symmetry-constrained chemisorption model clarifies
the distinction between domain-odd adsorbate spin
polarization and domain-even equilibrium energetics.
Together, these results connect bulk altermagnetic
electronic structure to local interfacial spin chemistry,
provide a facet-screening strategy for compensated
magnetic materials, and identify reactive adsorbates
as potential chemical probes of N\'eel order.

\section{Results}

\subsection{Facet Selection from Bulk Altermagnetic Spin Textures}
\label{sec:bulk_texture}

\begin{figure*}[t]
    \centering
    \includegraphics[width=\textwidth]{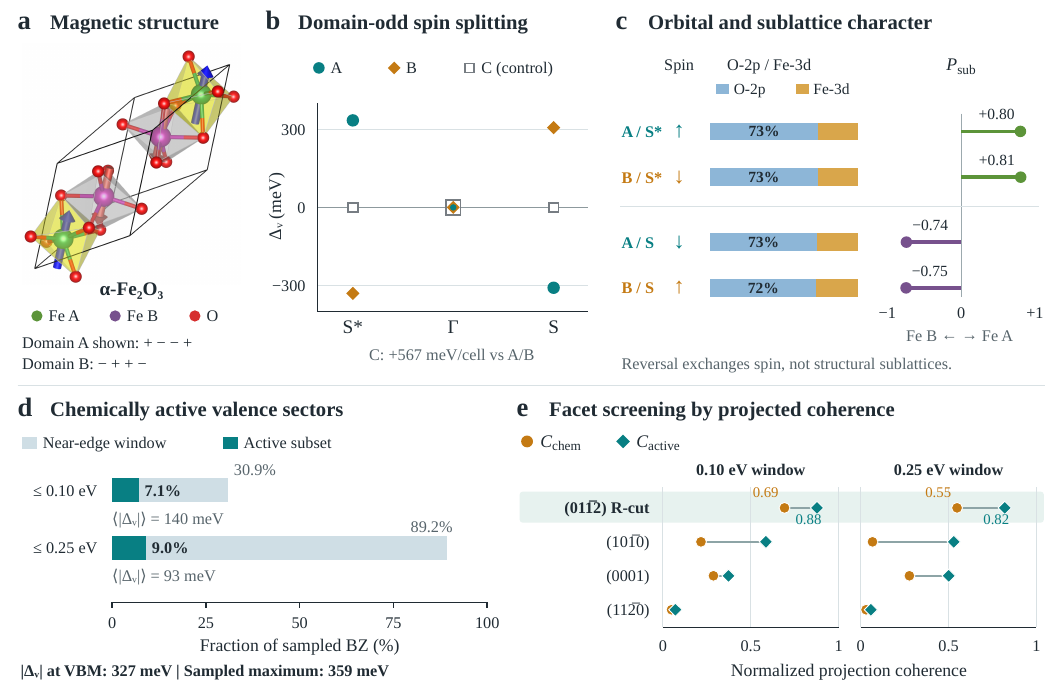}
    \caption{\textbf{Bulk altermagnetic spin texture and chemistry-weighted facet screening in hematite.}
    \textbf{a,} Corundum structure of $\alpha$-Fe$_2$O$_3$ showing the Fe spin arrangement in N\'eel domain A and the spin sequences of the two time-reversed domains. Green and purple Fe atoms denote the two fixed geometrical sublattices; red atoms denote oxygen.
    \textbf{b,} Signed valence-edge spin splitting $\Delta_v$ at the sampled momenta $S^*$, $\Gamma$, and $S$ for domains A and B and magnetic reference C. The coincident markers at $\Gamma$ denote zero splitting for all three configurations. The symbols represent discrete calculations, not a continuous band dispersion.
    \textbf{c,} Spin labels, relative O-$2p$/Fe-$3d$ orbital weights, and signed Fe-$3d$ sublattice polarization $P_{\rm sub}$ of representative upper-valence states. Domain reversal exchanges spin labels while preserving the dominant orbital and sublattice character.
    \textbf{d,} Fractions of the sampled bulk Brillouin zone within 0.10 and 0.25~eV of the global VBM (light bars), and the corresponding chemically active subsets (dark bars). Both fractions use the full $17\times17\times17$ mesh as the denominator; mean absolute splittings refer to all momenta in the respective energy windows. The splitting at the global VBM and the maximum sampled splitting are indicated separately.
    \textbf{e,} Chemistry-weighted ($C_{\rm chem}$) and active-state ($C_{\rm active}$) projection coherences of four candidate facets in the two near-VBM windows. The highlighted R-cut ranks first according to both criteria in each window.}
    \label{fig:fig1_bulk}
\end{figure*}

The first step toward chemically accessible spin polarization is to identify crystal orientations that retain the relevant bulk altermagnetic spin sectors upon projection onto a surface. Hematite provides a useful starting point because its collinear compensated order produces a substantial nonrelativistic valence-band spin splitting. We consider the two time-reversed N\'eel domains A and B, with Fe spin sequences $(+--+)$ and $(-++-)$, respectively, and a higher-energy magnetic reference C with sequence $(+-+-)$ [Figure~\ref{fig:fig1_bulk}(a,b)]. At the sampled momentum $S^*$, the signed valence-edge splitting, $\Delta_v(\bk)=E_v^{\uparrow}(\bk)-E_v^{\downarrow}(\bk)$, changes from $+334.6$ to $-330.6$~meV upon domain reversal; at $S$, it changes from $-308.7$ to $+306.7$~meV. The splitting vanishes at $\Gamma$ and at all three sampled momenta in reference C. The two N\'eel domains are energetically degenerate to the reported precision, whereas reference C lies 567~meV per computational cell higher in energy. We therefore use C as a magnetic symmetry control rather than a competing equilibrium phase. The characteristic splitting of approximately 0.3~eV is essentially unchanged by spin--orbit coupling, N\'eel-vector reorientation, and the weak-ferromagnetic canting included in the bulk controls (Supplementary Figures~S2 and S3), consistent with its predominantly nonrelativistic origin \cite{Verbeek2024,Xie2026}.

The orbital and sublattice character of these states provides a connection to local chemistry. At $S^*$ and $S$, O-$2p$ orbitals account for approximately 72--73\% of the combined O-$2p$ and Fe-$3d$ projected weight, while the Fe-$3d$ contribution is strongly sublattice polarized [Figure~\ref{fig:fig1_bulk}(c)]. For fixed geometrical Fe sublattices $\mathcal A$ and $\mathcal B$, define
\begin{equation}
P_{\rm sub}(n,\bk)=
\frac{W_{\mathcal A}^{d}(n,\bk)-W_{\mathcal B}^{d}(n,\bk)}
{W_{\mathcal A}^{d}(n,\bk)+W_{\mathcal B}^{d}(n,\bk)},
\end{equation}
where $W_{\mathcal A,\mathcal B}^{d}$ are the Fe-$3d$ projected weights of the selected state. At $S^*$, the upper valence state is predominantly associated with sublattice $\mathcal A$ ($P_{\rm sub}\simeq+0.80$), whereas at $S$ it is predominantly associated with sublattice $\mathcal B$ ($P_{\rm sub}\simeq-0.74$). N\'eel reversal exchanges the spin labels while leaving the orbital and geometrical sublattice character nearly unchanged. Thus, the spin texture is encoded in states with substantial oxygen character and a momentum-dependent Fe-sublattice contribution, providing an electronic basis for examining oxygen-containing adsorbates.

This correspondence is not restricted to the representative momenta. On the $17\times17\times17$ bulk mesh, the largest sampled $|\Delta_v|$ is 359~meV, and its magnitude at the global valence-band maximum (VBM) is 327~meV. Defining the distance from the global VBM as $\delta_v(\bk)=E_{\rm VBM}-\max[E_v^{\uparrow}(\bk),E_v^{\downarrow}(\bk)]$, the windows $\delta_v\leq0.10$ and $0.25$~eV contain 30.9\% and 89.2\% of the sampled momenta, respectively, with corresponding mean absolute splittings of 140 and 93~meV [Figure~\ref{fig:fig1_bulk}(d)]. Within these windows, 7.1\% and 9.0\% of all sampled momenta satisfy the active-state criteria of $|\Delta_v|\geq0.20$~eV, $|P_{\rm sub}|\geq0.6$, and $f_{\mathrm{O}-p}\geq0.6$, where $f_{\mathrm{O}-p}$ denotes the oxygen orbital fraction. The active sectors therefore occupy a finite portion of the sampled Brillouin zone rather than being confined to isolated momentum points (Supplementary Figure~S4).

To screen crystallographic facets, we group bulk states within a selected near-VBM window that share the same projected surface momentum $\bk_{\parallel}$ and quantify the cancellation of their signed spin splittings along the surface-normal direction $k_\perp$. We introduce the chemistry-weighted projection coherence
\begin{equation}
C_{\rm chem}=\frac{\displaystyle\sum_{\bk_{\parallel}}
\left|\displaystyle\sum_{k_\perp}w(\bk)\Delta_v(\bk)\right|}
{\displaystyle\sum_{\bk}w(\bk)|\Delta_v(\bk)|},
\qquad
w(\bk)=f_{\mathrm{O}-p}(\bk)|P_{\rm sub}(\bk)|.
\label{eq:chem_coherence}
\end{equation}
The normalization bounds $C_{\rm chem}$ between zero and one for a nonzero denominator. A high coherence indicates weak cancellation of opposite weighted spin splittings upon projection, whereas a low coherence indicates substantial overlap and cancellation of opposite-sign sectors. The related quantity $C_{\rm active}$ is obtained by restricting the coherence evaluation to the active-state subset (see the bulk-projection protocol in Section~II of the Supporting Information). The descriptors prioritize bulk states with both oxygen orbital weight and Fe-sublattice character; they do not represent the spectral polarization of an explicitly terminated surface.

Among the four low-index orientations considered, the $(01\bar{1}2)$ R-cut exhibits the largest values of both descriptors in both energy windows [Figure~\ref{fig:fig1_bulk}(e)]. For the 0.10-eV window, $C_{\rm chem}=0.692$ and $C_{\rm active}=0.877$; for the 0.25-eV window, the respective values are 0.548 and 0.820. The ranking of the R-cut is therefore robust with respect to the two near-edge windows considered. This criterion complements, rather than replaces, structural stability and surface-symmetry analysis \cite{Hu2026,Lange2026}. In particular, a high bulk-projection coherence does not guarantee a large net surface spin polarization or an enhanced catalytic activity. It motivates the explicit comparison of the R-cut and Fe-terminated $(0001)$ surfaces in the following section, where we examine whether the bulk spin texture can be accessed through compensating local surface channels.

\subsection{Compensated Local Spin Channels at Hematite Surfaces}
\label{sec:surface_transduction}

\begin{figure*}[t]
    \centering
    \includegraphics[width=\textwidth]{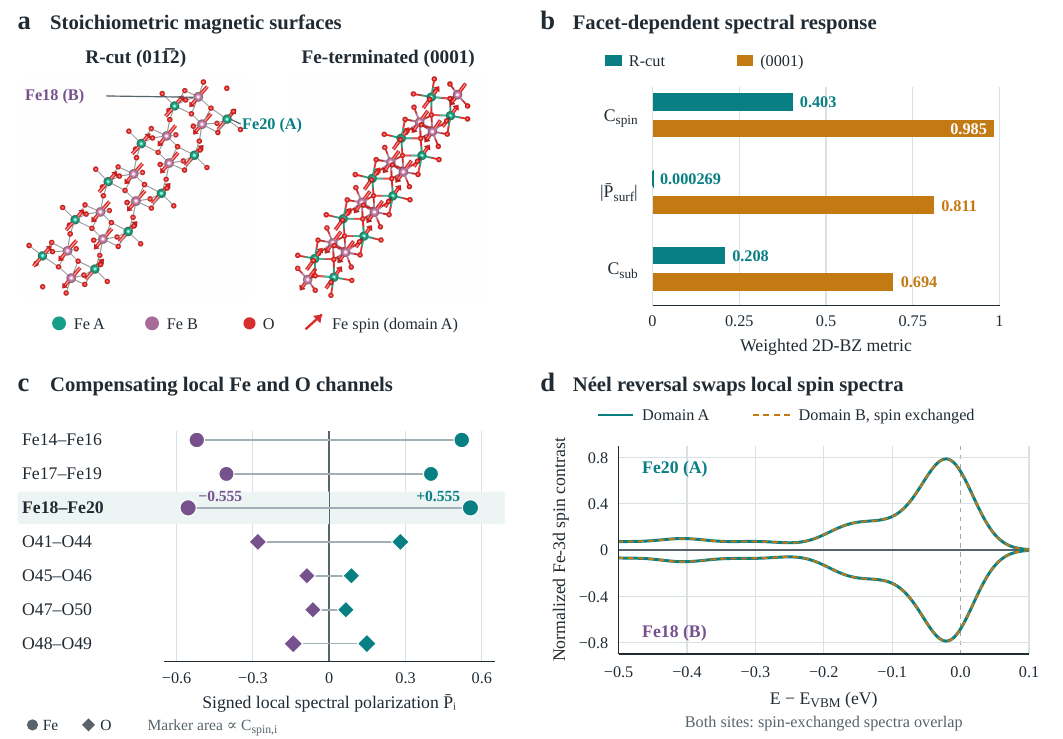}
    \caption{\textbf{Facet-dependent spectral compensation and
    local spin channels at hematite surfaces.}
    \textbf{a,} Relaxed stoichiometric R-cut $(01\bar{1}2)$ and
    Fe-terminated $(0001)$ slab structures in N\'eel domain A.
    Green and purple Fe atoms distinguish the fixed geometrical
    sublattices $\mathcal A$ and $\mathcal B$, red spheres denote
    oxygen, and arrows indicate Fe spin directions.
    The R-cut adsorption sites Fe18 and Fe20 are identified.
    \textbf{b,} Weighted surface spectral metrics: unsigned spin
    contrast $C_{\rm spin}$, magnitude of the signed polarization
    $|\overline P_{\rm surf}|$, and Fe-sublattice contrast
    $C_{\rm sub}$. The R-cut exhibits nearly complete signed
    spectral compensation despite its finite unsigned contrast.
    \textbf{c,} Signed local spectral polarization
    $\overline P_i$ of the seven R-cut Fe and O partner pairs.
    Circles and diamonds denote Fe and O, respectively, and marker
    area is proportional to the unsigned local spin contrast
    $C_{{\rm spin},i}$. Connecting lines associate partner sites;
    they do not represent a continuous spatial trajectory.
    The Fe18--Fe20 pair is highlighted.
    \textbf{d,} Energy-resolved normalized Fe-$3d$ spin contrast
    at the Fe18 and Fe20 sites, evaluated as the difference between
    the supplied normalized spin-up and spin-down spectral weights.
    Solid curves denote domain A; dashed curves denote domain B
    after exchanging spin labels. Energies are referenced to the
    respective valence-band maxima. The curves nearly overlap for
    each fixed site, demonstrating the domain-odd character of the
    local spectral spin contrast.}
    \label{fig:fig2_surface}
\end{figure*}

The bulk projection in Figure~\ref{fig:fig1_bulk}(e) identifies the
$(01\bar{1}2)$ R-cut as a candidate for preserving chemically relevant
altermagnetic spin sectors. To determine how this bulk property is
manifested at an actual interface, we compare relaxed, stoichiometric
50-atom slabs of the R-cut and the Fe-terminated $(0001)$ surface
[Figure~\ref{fig:fig2_surface}(a)], two established hematite
orientations \cite{Wang1998,Kraushofer2018,Stirner2018}.
Although both surfaces inherit the same bulk magnetic order, their
termination-dependent spectral responses need not be equivalent.
We characterize the unsigned spin contrast and signed spin
polarization of a surface region or atomic site $i$ by
\begin{equation}
 C_{{\rm spin},i}=
 \frac{\sum_{\mathbf{k}_{\parallel}} w_{\mathbf{k}}
 \int_{\mathcal W}|A_i^{\uparrow}-A_i^{\downarrow}|\,dE}
 {\sum_{\mathbf{k}_{\parallel}} w_{\mathbf{k}}
 \int_{\mathcal W}(A_i^{\uparrow}+A_i^{\downarrow})\,dE},
 \label{eq:surface_unsigned_main}
\end{equation}
\begin{equation}
 \overline P_i=
 \frac{\sum_{\mathbf{k}_{\parallel}} w_{\mathbf{k}}
 \int_{\mathcal W}(A_i^{\uparrow}-A_i^{\downarrow})\,dE}
 {\sum_{\mathbf{k}_{\parallel}} w_{\mathbf{k}}
 \int_{\mathcal W}(A_i^{\uparrow}+A_i^{\downarrow})\,dE},
 \label{eq:surface_signed_main}
\end{equation}
where $A_i^{\sigma}=A_i^{\sigma}(\mathbf{k}_{\parallel},E)$
is the spin-resolved spectral weight, $w_{\mathbf{k}}$ denotes the
surface-momentum integration weight, and $\mathcal W$ is the
upper-valence energy window. The corresponding Fe-sublattice
contrast $C_{\rm sub}$ is defined analogously using the
Fe-sublattice-resolved spectral weights (Supporting Information,
Section III). For nonzero spectral weight, the triangle inequality
ensures $|\overline P_i|\leq C_{{\rm spin},i}\leq1$.
The distinction between the two spin metrics is essential:
$C_{{\rm spin},i}$ retains spin contrast irrespective of its sign,
whereas $\overline P_i$ includes cancellation across the sampled
surface-momentum and energy window.

The two terminations exhibit markedly different spectral compensation
[Figure~\ref{fig:fig2_surface}(b)]. The Fe-terminated $(0001)$ surface
has a large unsigned contrast of $0.985$ and a signed polarization
of $0.811$, indicating a pronounced same-face spectral spin bias.
In contrast, the R-cut retains a substantial unsigned contrast of
$0.403$ while its signed polarization is only $2.69\times10^{-4}$.
The residual signed polarization is therefore less than $0.07\%$
of the unsigned contrast for this surface and energy window.
The Fe-sublattice contrasts of the R-cut and $(0001)$ surfaces are
$0.208$ and $0.694$, respectively. These results clarify why bulk
projection coherence and the spin polarization of a terminated
surface should be distinguished: the former quantifies cancellation
of bulk spin-splitting sectors upon projection, whereas the latter
also depends on surface symmetry, termination, and the distribution
of spectral weight. The R-cut is not selected because it has the
largest net surface polarization, but because its bulk projection
motivates a search for local spin channels with compensating signs.

The site-resolved spectral analysis reveals the microscopic content
of this compensation [Figure~\ref{fig:fig2_surface}(c)]. Opposite
signed polarizations occur among the seven identified Fe and O
partner pairs. Of particular chemical interest are Fe18
($\mathcal B$) and Fe20 ($\mathcal A$), which lie at the same
reported depth of $0.42$~\AA{} below the outermost surface and have
nearly identical unsigned spin contrasts of $0.6840$ and $0.6841$.
Their signed polarizations, however, are $-0.5547$ and $+0.5549$,
respectively. The compensation extends beyond this Fe pair to the
other sampled Fe and O partner sites, as also evident from the
site-resolved depth profiles (Supporting Information, Section III).
A nearly vanishing signed surface polarization thus coexists with
strong local spectral spin selectivity:
\begin{equation}
 \overline P_{\rm surf}\simeq0
 \quad\not\Rightarrow\quad
 \overline P_i\simeq0.
 \label{eq:local_compensation_main}
\end{equation}
An adsorbate interacting with a particular local coordination
environment can consequently access spin-polarized electronic
states even when the surface-integrated spectral response nearly
cancels. This statement concerns the selected electronic energy
window and does not, by itself, establish a vanishing integrated
magnetic moment of the surface or slab.

The connection of these local channels to the N\'eel order is
verified by comparing the two reversed magnetic domains at fixed
atomic geometry. Figure~\ref{fig:fig2_surface}(d) shows the
normalized Fe-$3d$ spin contrast at Fe18 and Fe20. After exchanging
the spin labels of domain B, its spectra  coincide with
those of domain A at both sites. 
The accompanying momentum-resolved surface spectra confirm spin
reversal with nearly unchanged dispersion (Supporting Information,
Section III). This establishes that the signs of the local
spectral channels track the underlying magnetic domain without
requiring structural modification. The existence of such local
channels is not exclusive to altermagnets; the distinctive role of
the bulk altermagnetic texture here is to motivate crystallographic
facet selection. The two opposite-spin Fe sites on the R-cut
provide a controlled setting for the next question: whether these
local spin polarizations survive chemical bond formation and
become imprinted on an adsorbed oxygen intermediate.

\subsection{N\'eel-Controlled Spin Transduction across Chemical Bonds}
\label{sec:adsorbate_transduction}

\begin{figure*}[t]
    \centering
    \includegraphics[width=\textwidth]{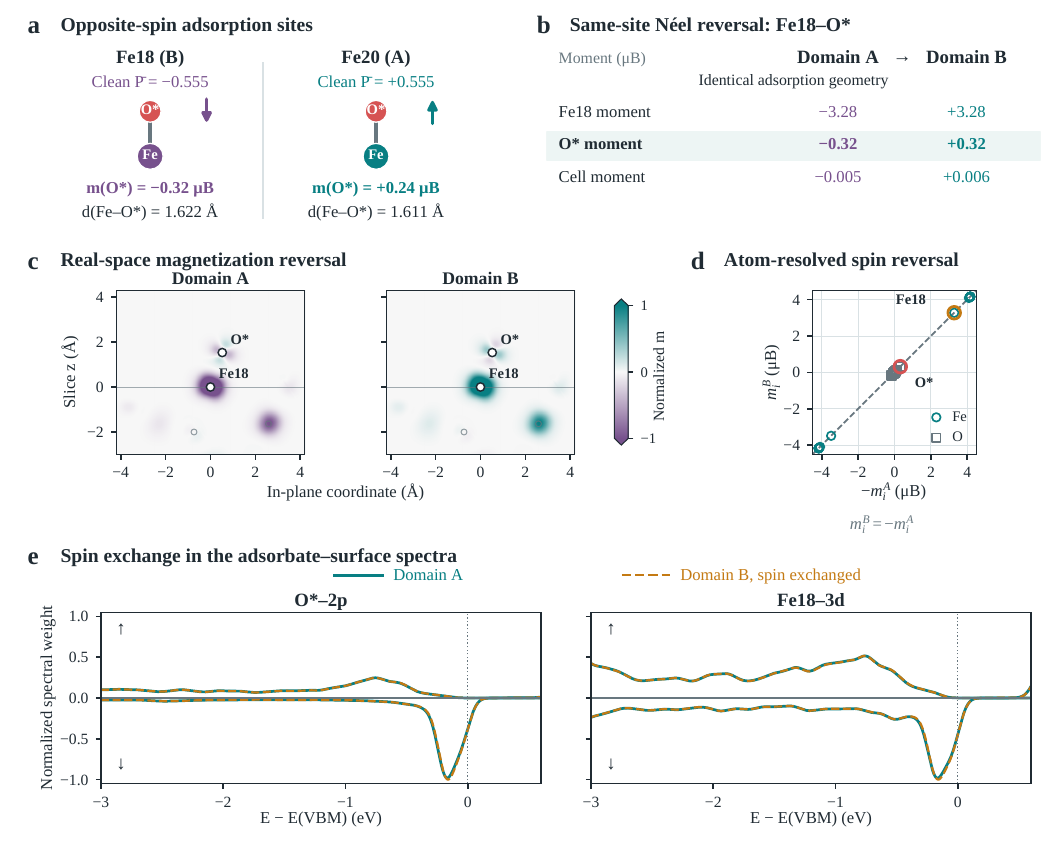}
    \caption{\textbf{N\'eel-controlled spin transduction across
    Fe--O chemical bonds on R-cut hematite.}
    \textbf{a,} Schematic local Fe--O$^*$ configurations at the
    partner sites, showing clean-site spectral polarizations,
    adsorbate PAW-sphere moments, and Fe--O bond lengths.
    Arrows indicate the sign of the oxygen moment.
    \textbf{b,} Same-site magnetic reversal of the Fe18--O$^*$
    configuration at identical atomic geometry.
    \textbf{c,} Real-space magnetization-density sections for the
    two magnetic domains, normalized by the common 99th percentile
    of the absolute magnetization density in the two slices, with
    colors saturated beyond $\pm1$.
    \textbf{d,} Atom-resolved PAW-sphere moments for all 51 atoms.
    The dashed line represents the exact reversal relation,
    $m_i^B=-m_i^A$.
    \textbf{e,} VBM-aligned O$^*$-2$p$ and Fe18-3$d$
    spin-resolved spectral weights. Domain B is shown after
    exchanging spin labels. Spin-down weights are plotted with a
    negative sign; each orbital panel is normalized by its maximum
    spectral weight across both domains and spin channels.
    The numerical conditions are given in the Supporting
    Information, Section IV.}
    \label{fig:fig3_Ostar}
\end{figure*}

The compensating local spectral channels identified on the R-cut
raise the question of whether their spin character survives chemical
bond formation. We examine atomic oxygen (O$^*$), a relevant
intermediate in hematite water oxidation \cite{Mesa2020,Xu2024}.
Adsorption at Fe18($\mathcal B$) and Fe20($\mathcal A$) produces
closely matched short Fe--O$^*$ bonds of $1.622$ and $1.611$~\AA,
respectively [Figure~\ref{fig:fig3_Ostar}(a)]. The opposite signs of the clean-site spectral polarizations
are retained in the adsorbate PAW-sphere moments of approximately
$-0.32$ and $+0.24~\mu_{\rm B}$, respectively. The unequal magnitudes are
allowed because these are spatially distinct sites, not a
same-site magnetic-reversal pair.
In particular, adsorption at Fe20 yields a finite integrated cell
moment of approximately $-2~\mu_{\rm B}$, whereas the Fe18
branch is nearly magnetically compensated. Reversing the initial
O$^*$ spin seed leaves the final spin sign unchanged at each site
(Supporting Information, Section IV). A complementary fixed-geometry comparison at Fe18, in which
the two nearest Fe neighbours are reversed while the
adsorption-site Fe spin is preserved, leaves the O$^*$
moment nearly unchanged at $-0.31~\mu_{\rm B}$.
These results indicate that the local Fe exchange environment
predominantly selects the adsorbate spin sign in the
configurations examined.

To isolate the magnetic response from differences in local chemistry,
we compare two reversed N\'eel domains at identical Fe18--O$^*$
geometry [Figure~\ref{fig:fig3_Ostar}(b)]. The local Fe moment reverses
from approximately $-3.28$ to $+3.28~\mu_{\rm B}$, accompanied by
a reversal of the oxygen moment from approximately $-0.32$ to
$+0.32~\mu_{\rm B}$. The integrated cell magnetization remains
negligible in both configurations. The fixed-geometry comparison
thus demonstrates the transfer of magnetic-domain information
to a chemically bound oxygen state without requiring a substantial
net magnetic moment. The numerical conditions of the magnetic
reversal are documented in the Supporting Information.

The real-space magnetization density provides a microscopic
picture of this response [Figure~\ref{fig:fig3_Ostar}(c)].
The spin density surrounding the Fe--O$^*$ bond and neighbouring
Fe sites reverses while the atomic structure remains unchanged.
The atom-resolved magnetic moments follow the corresponding
reversal relation, $m_i^{B}\simeq-m_i^{A}$ 
[Figure~\ref{fig:fig3_Ostar}(d)].
The adsorbate spin therefore transforms together with the
magnetic configuration of the substrate, reflecting its
incorporation into the local spin-polarized electronic environment.

The orbital-resolved spectra further identify the electronic
character of the response. The O$^*$-$2p$ and Fe18-$3d$
spin-resolved spectral weights of the two domains nearly coincide
after exchanging the spin labels of domain B
[Figure~\ref{fig:fig3_Ostar}(e)]. Their dominant upper-valence
spin-polarized features therefore transform together under
magnetic reversal. This is consistent with the adsorbate becoming
part of a spin-polarized Fe--O electronic state. An independent
fixed-geometry reversal at Fe20 reproduces the oxygen-spin sign
change, from $+0.240$ to $-0.236~\mu_{\rm B}$, although that
branch retains a finite integrated cell moment of approximately
$\pm2~\mu_{\rm B}$ (Supporting Information, Section IV).

Previous calculations have shown that magnetic configurations
can affect molecular oxygen adsorption on hematite
\cite{Elsayed2025}. Here the comparison addresses a distinct
question: the spin character of a chemically bound oxygen state
under same-site reversal of the substrate order. Global spin
reversal and local exchange are not unique to altermagnets.
The significance of our result is their realization on a facet
selected from the bulk altermagnetic spin texture, where strong
local spectral polarization coexists with nearly vanishing
signed surface polarization. The oxygen intermediate thus
provides a potential local probe of the magnetic configuration
without requiring a substantial net magnetic moment in the
Fe18 slab--adsorbate state. This motivates examining whether
the opposite local spin characters persist for other oxygen
evolution intermediates and how they relate to their reaction
thermodynamics.

\subsection{Opposite Adsorbate Spin and Similar Oxygen Evolution Thermodynamics}
\label{sec:OER}

\begin{figure*}[t]
    \centering
    \includegraphics[width=\textwidth]{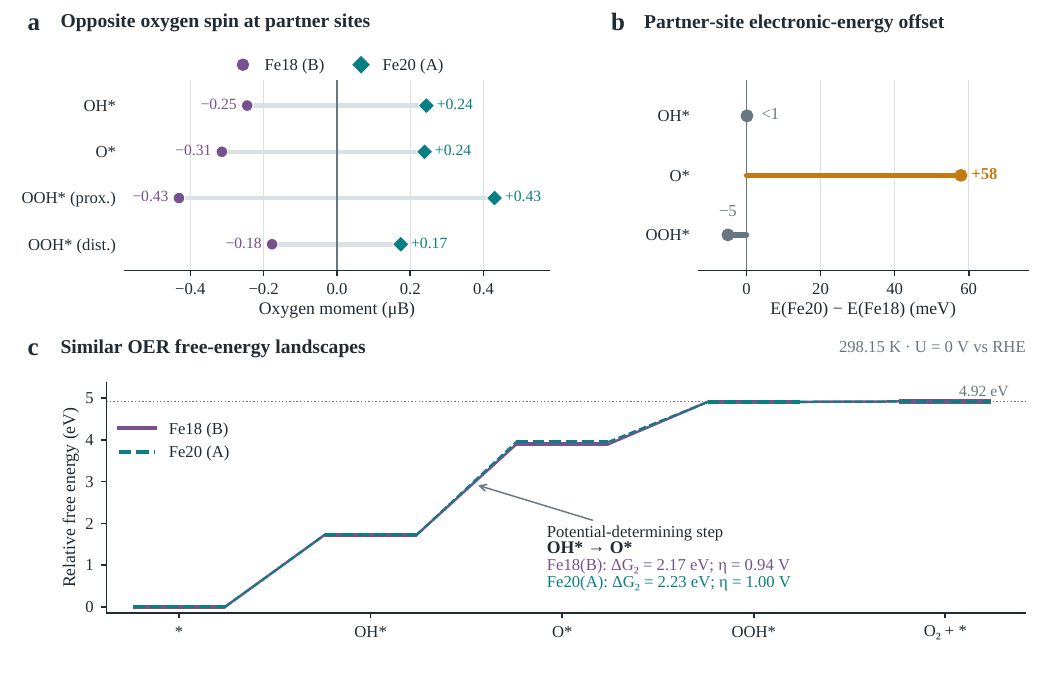}
    \caption{\textbf{Opposite oxygen spin and similar oxygen evolution
    thermodynamics at R-cut partner sites.}
    \textbf{a,} Oxygen PAW-sphere magnetic moments for OH$^*$, O$^*$,
    and OOH$^*$ at Fe18($\mathcal B$) and Fe20($\mathcal A$).
    The proximal and distal oxygen atoms of OOH$^*$ are shown
    separately. \textbf{b,} Signed electronic-energy offsets
    $\delta E_X=E_{20}(X^*)-E_{18}(X^*)$.
    \textbf{c,} CHE free-energy profiles at 298.15~K, pH~0 and
    $U=0$~V versus RHE, including adsorbate zero-point corrections.
    OH$^*\rightarrow$O$^*$ is the potential-determining step for
    both branches. Connecting segments are guides to the eye,
    not reaction barriers.}
    \label{fig:fig4}
\end{figure*}

The local spin polarization of the R-cut partner sites is retained
across chemically distinct intermediates of the associative oxygen
evolution reaction (OER) [Figure~\ref{fig:fig4}(a)]. For OH$^*$,
the oxygen moments at Fe18 and Fe20 are approximately $-0.25$ and
$+0.24~\mu_{\rm B}$, respectively, with essentially identical Fe--O
bond lengths of 1.83~\AA. Atomic oxygen retains opposite moments of
$-0.31$ and $+0.24~\mu_{\rm B}$ at Fe--O distances of 1.622 and
1.611~\AA, respectively. Remarkably, both oxygen atoms of OOH$^*$
carry the same spin sign within each adsorption branch, with a larger
moment on the proximal oxygen ($\simeq\pm0.43~\mu_{\rm B}$) than on
the distal oxygen ($\simeq\pm0.18~\mu_{\rm B}$). The O--O distances
are approximately 1.39~\AA{} at both sites. The opposite spin character
therefore persists across hydroxyl, atomic oxygen, and hydroperoxyl
adsorption states, despite their different bonding environments.

The electronic energetics exhibit a contrasting response. Defining
the partner-site offset as $\delta E_X=E_{20}(X^*)-E_{18}(X^*)$,
we find that OH$^*$ and OOH$^*$ differ by less than 1 and approximately
5~meV in magnitude, respectively, whereas O$^*$ exhibits a larger
offset of 58~meV [Figure~\ref{fig:fig4}(b)]. These offsets compare
spatially distinct sites and are not an energy splitting under
same-site N\'eel reversal. The Fe20--O$^*$ state also carries a finite
cell moment of approximately $-2~\mu_{\rm B}$, in contrast to the
nearly compensated Fe18--O$^*$ state. Thus the opposite local spin
character does not imply equivalence of the complete magnetic or
chemical states.

The thermodynamic implications are examined using the computational
hydrogen electrode (CHE) at 298.15~K
\cite{Norskov2004CHE,Rossmeisl2007OER}.
Figure~\ref{fig:fig4}(c) shows the free-energy profiles at zero applied
potential, including adsorbate zero-point corrections. Both profiles
identify OH$^*\rightarrow$O$^*$ as the potential-determining step,
with free-energy increments of 2.17 and 2.23~eV for Fe18 and Fe20,
respectively. The corresponding nominal thermodynamic overpotentials
are 0.94 and 1.00~V. The energetic cost of forming O$^*$ is consistent
with previous mechanistic studies of hematite
\cite{Zhang2016,Xu2024,Awulachew2025}.
Within the ideal-surface CHE approximation, the two adsorption branches
exhibit similar thermodynamic landscapes despite their opposite local
spin polarizations. The small site-dependent energy offsets should
not be interpreted as a quantitative activity ranking; the limitations
of the structural and vibrational treatment are described in the
Supporting Information.

These results distinguish local spin functionality from catalytic
thermodynamics. The magnetic configuration is reflected in the spin
character of the adsorbed oxygen species, without a correspondingly
large separation of the two calculated free-energy profiles. The
CHE analysis does not determine reaction barriers, rates, or the spin
state of evolved molecular oxygen. The distinction between opposite
spin at different sites and exact symmetry relations for same-site
magnetic reversal motivates the framework developed below.

\subsection{Symmetry of Interfacial Spin and Chemical Readout of N\'eel Order}
\label{sec:model_readout}

\begin{figure*}[t]
    \centering
    \includegraphics[width=\textwidth]{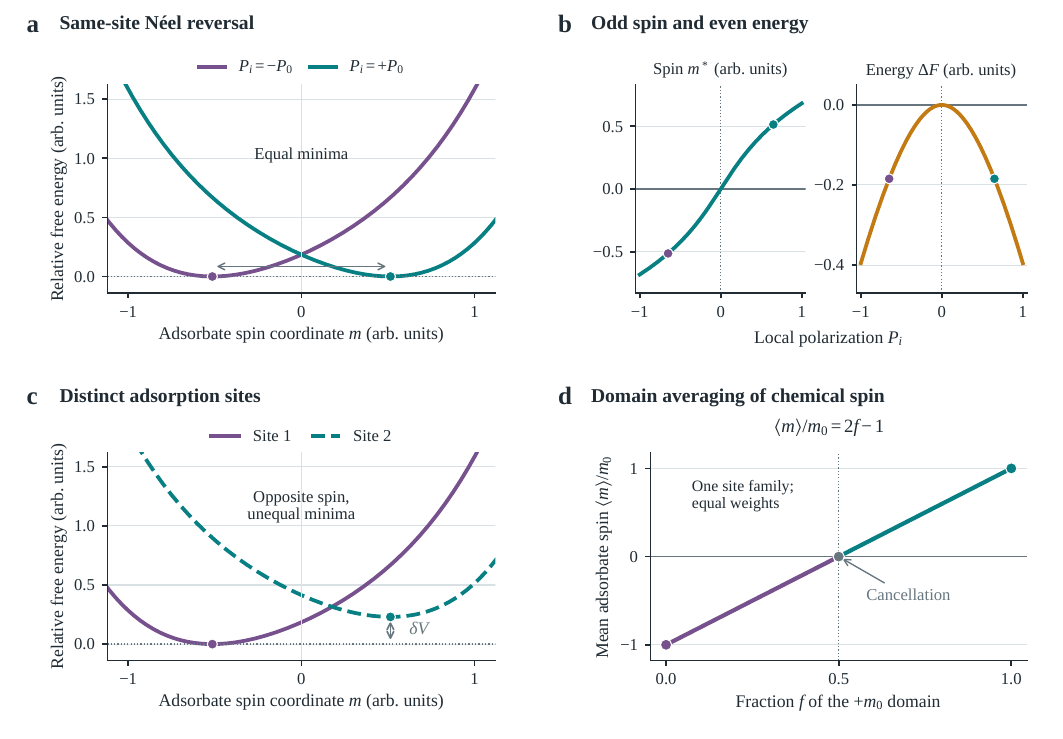}
    \caption{\textbf{Symmetry of adsorbate spin, equilibrium energy and chemical readout.}
    \textbf{a,} Same-site magnetic reversal exchanges the preferred adsorbate spin coordinates while preserving the minimized energy.
    \textbf{b,} Equilibrium spin $m^*$ and magnetic stabilization $\Delta F=\mathcal F_{X,\min}(P_i)-\mathcal F_{X,\min}(0)$ as functions of local spectral polarization. The spin is odd and the energy is even under reversal of $P_i$.
    \textbf{c,} Distinct adsorption sites may have unequal minima despite opposite preferred spin. An illustrative site-dependent offset $\delta V$ is added to the second landscape; the reference energy in each of (a) and (c) is the lower minimum.
    \textbf{d,} Predicted mean adsorbate spin for a single adsorption-site family with equal response weights in opposite magnetic domains. The fraction $f$ refers to the domain with positive adsorbate spin $+m_0$. Equal fractions cancel the mean signal.
    Panels (a)--(c) are dimensionless model illustrations at fixed $q$ with $a_X=b_X=\lambda_X=1$, $P_0=0.65$, and $\delta V=0.23$ in (c); they are not fitted to the DFT data. Panel (d) is an idealized ensemble average.}
    \label{fig:fig5}
\end{figure*}

The preceding results reveal a distinction between the spin character of a chemical bond and its equilibrium energetics. To describe this distinction, we consider a minimal local free-energy functional for intermediate $X$ at a fixed adsorption site,
\begin{equation}
\mathcal F_X(q,m;P_i)=V_X(q)+\frac{a_X(q)}{2}m^2
+\frac{b_X(q)}{4}m^4-\lambda_X(q)P_i m,
\label{eq:model_main}
\end{equation}
where $q$ is a time-reversal-even chemical coordinate, $m$ is a signed spin coordinate of the adsorbate--surface hybrid state, and $P_i\equiv\overline P_i$ is the signed local spectral polarization of the substrate. The coupling $-\lambda_XP_i m$ represents local exchange and hybridization in a phenomenological form. In the absence of an external time-reversal-odd perturbation, reversal of the complete magnetic state at fixed structure gives $(P_i,m)\rightarrow(-P_i,-m)$, and consequently
\begin{equation}
\mathcal F_X(q,m;P_i)=\mathcal F_X(q,-m;-P_i).
\end{equation}
For a unique equilibrium minimum, or for a pair of symmetry-related minima, the preferred spin and minimized energy satisfy
\begin{align}
m_X^*(-P_i)&=-m_X^*(P_i),\\
\mathcal F_{X,\min}(-P_i)&=\mathcal F_{X,\min}(P_i).
\end{align}
Figure~\ref{fig:fig5}(a) illustrates this relation. The same-site O$^*$ reversal in Figure~\ref{fig:fig3_Ostar} exemplifies the odd spin response on the R-cut.

The physical origin of the spin--energy distinction is evident from the stationarity condition $a_Xm_X^*+b_X(m_X^*)^3=\lambda_XP_i$. For a stable unpolarized reference of the spin coordinate ($a_X>0$, $b_X\geq0$), the weak-response limit gives
\begin{equation}
m_X^*\simeq\frac{\lambda_X}{a_X}P_i,\qquad
\Delta\mathcal F_X\simeq-\frac{\lambda_X^2}{2a_X}P_i^2,
\end{equation}
where $\Delta\mathcal F_X$ is measured relative to the minimum at $P_i=0$ at the same $q$. The leading spin response is linear and odd in $P_i$, whereas the magnetic energy stabilization is quadratic and even [Figure~\ref{fig:fig5}(b)]. The parity relations do not depend on the weak-response approximation. The model curves illustrate these symmetry properties rather than quantify the coupling constants of hematite.

The symmetry of same-site reversal does not impose energy equality on arbitrary distinct adsorption sites. At Fe18 and Fe20, the local chemical-energy background and the response coefficients may differ, allowing opposite adsorbate spin with unequal equilibrium energies [Figure~\ref{fig:fig5}(c)]. This accounts qualitatively for the coexistence of opposite spin and similar, but not identical, thermodynamic profiles in Figure~\ref{fig:fig4}. The site-dependent energy offsets cannot be assigned uniquely to magnetic exchange. The symmetry principle is shared by magnetic interfaces more generally; its significance here lies in the realization of the local spin response on a facet selected from the bulk altermagnetic texture.

A direct experimental implication is the reversal of a spin-sensitive, adsorbate-resolved signal upon switching the magnetic domain. For an ensemble of the same adsorption-site family, with equal coverage and response weights in the two opposite domains, their spin contributions yield $\langle m\rangle/m_0=2f-1$, where $m_0$ is the positive moment magnitude and $f$ is the fraction of the $+m_0$ domain [Figure~\ref{fig:fig5}(d)]. Equal domain populations cancel the mean signal even though the local moments remain finite. Opposite local channels within a single domain can also cancel a spatially averaged signal, motivating site- or domain-resolved detection. The Morin transition provides a complementary experimental comparison: below $T_{\rm M}$ the easy-axis phase lacks weak ferromagnetism, while above $T_{\rm M}$ the easy-plane phase is canted \cite{Ozdemir2008,Lebrun2018}. The large bulk altermagnetic splitting persists across the reorientation \cite{Verbeek2024,Xie2026}, making the compensated phase particularly useful for separating the local response from a weak-ferromagnetic contribution. Combining established probes of magnetic order in hematite \cite{GalindezRuales2025,Pan2026} with oxygen-sensitive spin spectroscopy could test this prediction. The central functional opportunity is thus a chemical readout of compensated magnetic order, rather than a necessary change in equilibrium catalytic energetics.

\section{Discussion}

The connection between bulk altermagnetism and interfacial spin
chemistry involves two distinct mechanisms. The momentum-dependent
spin splitting and orbital character of the bulk states provide a
basis for selecting crystallographic orientations, whereas the spin
character of a chemical bond is governed by the local exchange and
hybridization at the adsorption site. The chemistry-weighted
projection descriptor complements symmetry-based classifications
of magnetic surfaces \cite{Hu2026,Lange2026} by incorporating the
orbital and sublattice character of the electronic states relevant
to adsorption. Its application to hematite identifies the R-cut as
a promising orientation for accessing opposite local spin channels
within a spectrally compensated surface. The descriptor is a
bulk-based screening criterion rather than a quantitative predictor
of adsorption-induced spin polarization. This distinction suggests a
materials-design strategy in which crystallographic orientation and
local coordination play complementary roles in interfacial spin
engineering.

The ability to encode magnetic order in a chemical bond provides a
perspective complementary to spin-dependent catalysis and emerging
chemo-spintronics \cite{Cao2023,Ren2021,Yu2025,Jang2026}.
Previous studies of hematite have elucidated the roles of surface
coverage, multihole chemistry, and interfacial water in oxygen
evolution, as well as the influence of magnetic configurations on
oxygen adsorption \cite{Mesa2020,Xu2024,Awulachew2025,Elsayed2025,
SongInterface2026}. Here, the emphasis is on the magnetic information
carried by individual reaction intermediates. Reversal of the
adsorbate spin at an unchanged adsorption geometry illustrates how
this information can be encoded in a chemical state without a
substantial net magnetic moment, as demonstrated for the Fe18--O$^*$
configuration. Although local exchange and the symmetry of magnetic
reversal are not exclusive to altermagnets, their combination with
orientation-dependent bulk spin textures offers a route to designing
chemically accessible spin channels in these materials.

A particularly important consequence is that the spin character of
an intermediate and its equilibrium energetics need not respond in
the same way to magnetic reversal. The domain-odd adsorbate spin is
sensitive to the sign of the magnetic order, whereas the equilibrium
energy of time-reversed states at the same site is invariant in the
absence of an external time-reversal-odd perturbation. Consequently,
a spin-sensitive chemical observable can contain magnetic information
that is absent from the corresponding equilibrium adsorption energy.
The coexistence of opposite local spin channels also means that
spatial or site averaging can obscure this information. A direct
experimental test would correlate an independently identified
N\'eel domain with an adsorbate-sensitive spin signal, rather than
rely on changes in catalytic activity alone.

The present calculations address ideal stoichiometric surfaces and
selected adsorption configurations. Establishing the persistence of
the predicted spin response under electrochemical operating
conditions requires accounting for hydration, surface reconstruction,
coverage, and electrode potential. The CHE profiles provide a
thermodynamic comparison of the selected states, not a determination
of reaction kinetics or a quantitative ranking of catalytic activity.
The structural and vibrational approximations are described in the
Supporting Information. Extending the facet-screening strategy to
other altermagnetic compounds and chemically active interfaces would
establish its broader applicability.

\section{Conclusion}

First-principles calculations and symmetry analysis identify a
facet-selective route to N\'eel-controlled interfacial spin chemistry
in hematite. A chemistry-weighted projection of the bulk
altermagnetic spin texture selects the R-cut among the investigated
orientations, where opposite local spectral polarizations coexist
with nearly complete signed spectral compensation. At the Fe18
adsorption site, N\'eel reversal reverses the bound oxygen spin at
fixed geometry while preserving near-zero total magnetization.
Opposite oxygen spin character persists across OH$^*$, O$^*$, and
OOH$^*$ at partner sites with similar calculated OER thermodynamics.
The distinction between domain-odd adsorbate spin and domain-even
equilibrium energy identifies reactive adsorbates as potential local
probes of magnetic order and suggests a strategy for engineering
spin-active interfaces in altermagnetic materials.

\section{Computational Methods}

\subsection{Electronic-Structure Calculations}
Spin-polarized density functional theory (DFT) calculations were
performed using the Vienna Ab initio Simulation Package (VASP 6.3)
with the projector-augmented-wave method, the Perdew--Burke--Ernzerhof
exchange--correlation functional, and the Dudarev DFT+$U$ approach
\cite{Kresse1996,KresseJoubert1999,PBE1996,Dudarev1998}.
A plane-wave cutoff of 550~eV and an effective Hubbard interaction
$U_{\rm eff}=4$~eV on Fe-$3d$ orbitals were used. The bulk
altermagnetic texture was sampled on a $17\times17\times17$ mesh.
The principal surface and adsorption calculations employed collinear
magnetic configurations without spin--orbit coupling (SOC). SOC was
included separately to examine the bulk electronic structure for
N\'eel-vector orientations relevant to the Morin transition.

\subsection{Surfaces and Interfacial Spin Analysis}
The stoichiometric $(01\bar{1}2)$ R-cut and Fe-terminated $(0001)$
surfaces were modeled using 50-atom slabs. The central slab region was
constrained, while the exposed layers and adsorbates were allowed to
relax. Surface spectral quantities were evaluated on a
$21\times21\times1$ $\Gamma$-centered mesh. The adsorption-energy
calculations employed $K_{\rm spacing}=0.18$~\AA$^{-1}$ and
$\Gamma$-centered sampling. The target electronic energy tolerance
was $10^{-6}$~eV for production statics, with a nominal relaxation
force threshold of 0.02~eV~\AA$^{-1}$.
The bulk-projection descriptors and surface spectral metrics were
constructed from orbital- and site-projected electronic states as
defined in the Results and Supporting Information. For the same-site
magnetic reversal, the atomic geometry was held fixed and symmetry
operations that could relabel the magnetic state were disabled.
Local moments refer to PAW-sphere projections, while the whole-cell
moment is the integrated spin magnetization.

\subsection{Oxygen Evolution Thermodynamics}
Reaction free energies were estimated at 298.15~K within the
computational hydrogen electrode (CHE) framework
\cite{Norskov2004CHE,Rossmeisl2007OER}. Adsorbate zero-point
energies were evaluated using finite-displacement partial Hessians
with the substrate held fixed. Molecular H$_2$ and H$_2$O were treated
in isolated supercells, with their chemical potentials evaluated as
described in the Supporting Information. At pH~0 and electrode
potential $U$, the proton--electron chemical potential is
$G(\mathrm H^++e^-)=\tfrac12G(\mathrm H_2)-eU$.
The overall four-electron water-oxidation free energy was fixed at
4.92~eV, avoiding direct use of the DFT energy of gas-phase O$_2$.
The thermodynamic limiting potential was obtained from the largest
zero-potential step free energy divided by $e$. These estimates
refer to selected ideal-surface adsorption states; the structural,
vibrational, and spectral-analysis details are provided in the
Supporting Information.


\section*{Data and Code Availability}

The data supporting the findings of this study and the custom 
Python scripts used to construct the bulk-to-surface altermagnetic 
projection descriptors, evaluate the spin-resolved surface metrics, 
process the adsorption and magnetic-moment data, and generate the 
OER free-energy analyses are available from the corresponding 
authors upon reasonable request. First-principles calculations 
were performed using the Vienna Ab initio Simulation Package 
(VASP), version 6.3, which is proprietary software and is not 
redistributed with this work. The computational parameters 
required to reproduce the reported calculations are provided 
in the Methods and Supporting Information.

\bibliography{references}

\section*{Acknowledgements}
The authors thank Nicola Seriani for helpful discussions that improved this work. Authors  acknowledge computational resources provided by the Interdisciplinary Centre for Mathematical and Computational Modelling, University of Warsaw, under grants g91-1418, g91-1419, g96-1808, g96-1809, and g103-2540, and by the Poznań Supercomputing and Networking Center under grants pl0267-01, pl0365-01, pl0807, and pl0471-01.

\section*{Funding}
M.B.T. acknowledges support from the Polish National Agency for Academic Exchange (NAWA) under the ULAM Programme, project BPN/ULM/2025/1/00156/U/00001. This work was supported by the Foundation for Polish Science through the MagTop project, FENG.02.01-IP.05-0028/23, co-financed by the European Union under the European Funds for a Smart Economy Programme 2021–2027.

\section*{Author contributions}
M.B.T. conceived the study, designed and supervised the research, developed the computational and analysis strategy, performed the Python-based data analysis, and coordinated the project. S.I.V. performed part of the density-functional-theory calculations and contributed to data visualization and figure preparation. C.A.  contributed to the interpretation and discussion of the results and to the development of the manuscript. M.B.T. and S.I.V  contributed to writing the original draft. All authors discussed the results, critically revised the manuscript, and approved the final version.

\section*{Competing interests}
The authors declare no competing interests.

\end{document}


\title{Supporting Information for\\[3pt]
N\'eel-Controlled Interfacial Spin Chemistry in Altermagnetic Hematite}

\author{Sahar Izadi Vishkayi\orcidlink{0000-0002-0314-1007}}
\affiliation{International Research Centre MagTop, Institute of Physics, Polish Academy of Sciences, Aleja Lotnik\'ow 32/46, PL-02668 Warsaw, Poland}

\author{Carmine Autieri\orcidlink{0000-0002-5008-8165}}
\email{autieri@magtop.ifpan.edu.pl}
\affiliation{International Research Centre MagTop, Institute of Physics, Polish Academy of Sciences, Aleja Lotnik\'ow 32/46, PL-02668 Warsaw, Poland}

\author{Meysam Bagheri Tagani\orcidlink{0000-0001-7065-3195}}
\email{mtagani@magtop.ifpan.edu.pl}
\affiliation{Department of Physics, University of Guilan, P. O. Box 41335-1914, Rasht, Iran}
\affiliation{International Research Centre MagTop, Institute of Physics, Polish Academy of Sciences, Aleja Lotnik\'ow 32/46, PL-02668 Warsaw, Poland}

\date{\today}

\maketitle
\section{Computational details}
\label{sec:SI_methods}
\subsection{Electronic structure and magnetic configurations}
The electronic structure was calculated with VASP 6.3 using the PAW
method, PBE functional, and Dudarev DFT+$U$ treatment
\cite{Kresse1996,KresseJoubert1999,PBE1996,Dudarev1998}.
The plane-wave cutoff was 550~eV and $U_{\rm eff}=4$~eV was applied to
Fe-$3d$ states. The bulk texture was sampled on a
$17\times17\times17$ mesh; the surface spectral summaries were
obtained on a $21\times21\times1$ $\Gamma$-centered mesh.
The principal slab and adsorption calculations were collinear and
nonrelativistic. SOC was included for the bulk magnetic configurations
discussed in Section~II. The 50-atom slabs contain 20 Fe and 30 O
atoms before adsorption. The central region was constrained and
relaxation was allowed in the exposed region and adsorbates.
The production adsorption static input settings use Gaussian smearing
(\texttt{ISMEAR=0}, \texttt{SIGMA=0.05}~eV),
$K_{\rm spacing}=0.18$~\AA$^{-1}$, and $\Gamma$-centered sampling.
For same-site reversals, the geometry is kept identical and symmetry
operations that could relabel the magnetic order are disabled.
The nominal electronic and ionic tolerances are $10^{-6}$~eV and
0.02~eV~\AA$^{-1}$, respectively, for the production energy
calculations and the structural relaxations. The particular
fixed-geometry reversal and O$^*$ configurations are specified
in Sections~IV and V.

\subsection{Vibrational and molecular references}
Partial Hessians were evaluated by finite differences
(\texttt{IBRION=5}, \texttt{NFREE=2}, displacement 0.015~\AA),
displacing only the adsorbate atoms. H$_2$ and H$_2$O were modeled
in 20~\AA{} cubic supercells with $\Gamma$-point sampling; only the
internal molecular modes contribute to their zero-point energies.
The molecular chemical potentials and adsorbate corrections used
in the CHE model are specified in Section~V.

\section{Bulk altermagnetic reference and facet screening}
\label{sec:SI_bulk}
\subsection{Bulk structure and electronic reference}
\begin{figure}[!htbp]
\centering
\includegraphics[width=0.79\linewidth]{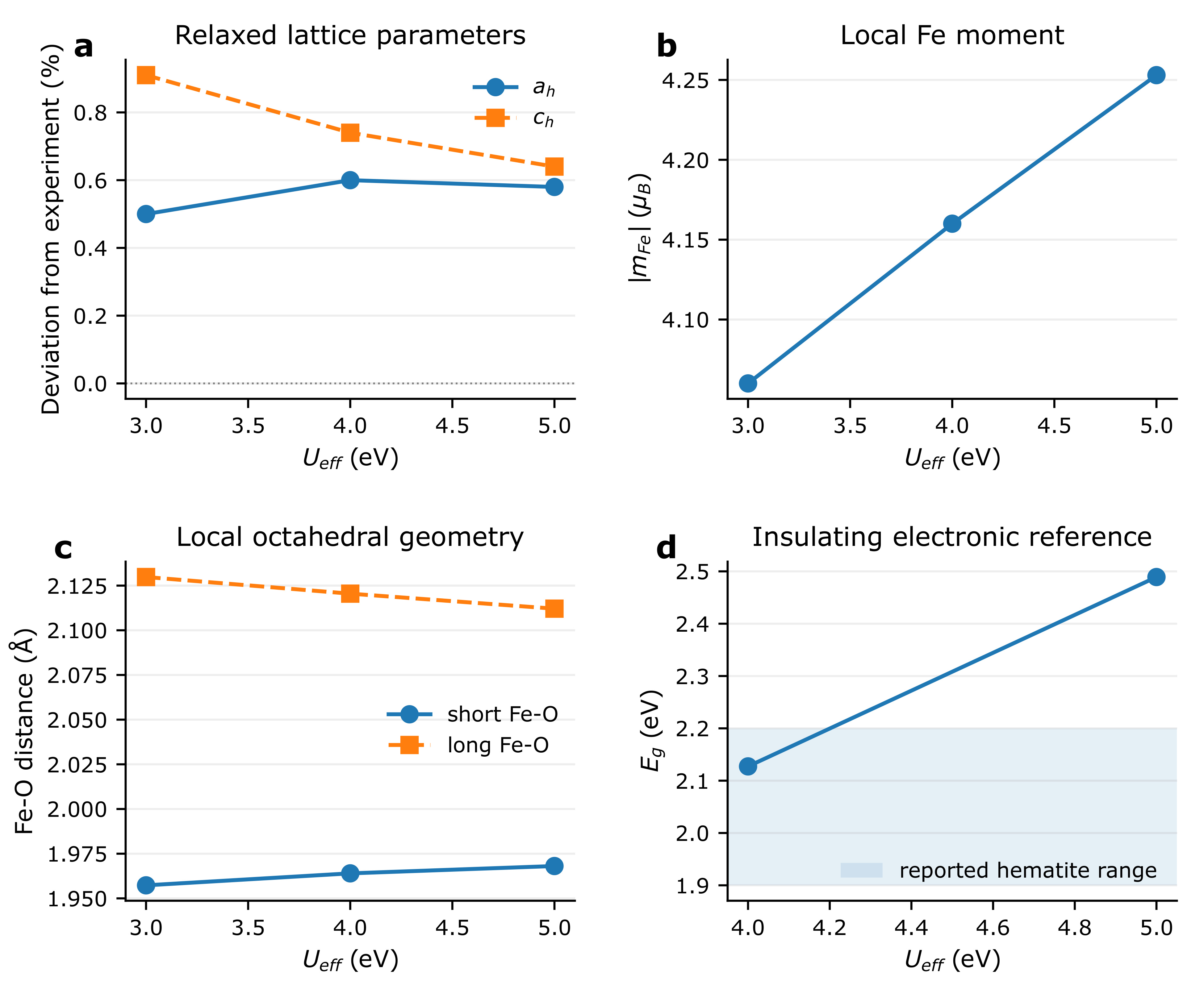}
\caption{\textbf{Bulk structure and electronic reference.}
Relaxed lattice parameters, local Fe moments, Fe--O distances,
and electronic gaps as functions of $U_{\rm eff}$. The calculations
reported in the main text use $U_{\rm eff}=4$~eV.}
\label{fig:SI_Uscan}
\end{figure}

Figure~\ref{fig:SI_Uscan} summarizes the structural and electronic
reference for $U_{\rm eff}=3$--5~eV. At $U_{\rm eff}=4$~eV the
relaxed hexagonal lattice parameters are $a=5.068$~\AA{} and
$c=13.873$~\AA, with a local Fe moment of approximately
$4.16~\mu_{\rm B}$ and short and long Fe--O distances of
1.964 and 2.121~\AA. The calculated band gap of approximately
2.12~eV is consistent with the established hematite scale
\cite{Jha2024}.

\subsection{Magnetic configurations and orbital character}
\begin{figure}[!htbp]
\centering
\includegraphics[width=0.98\linewidth]{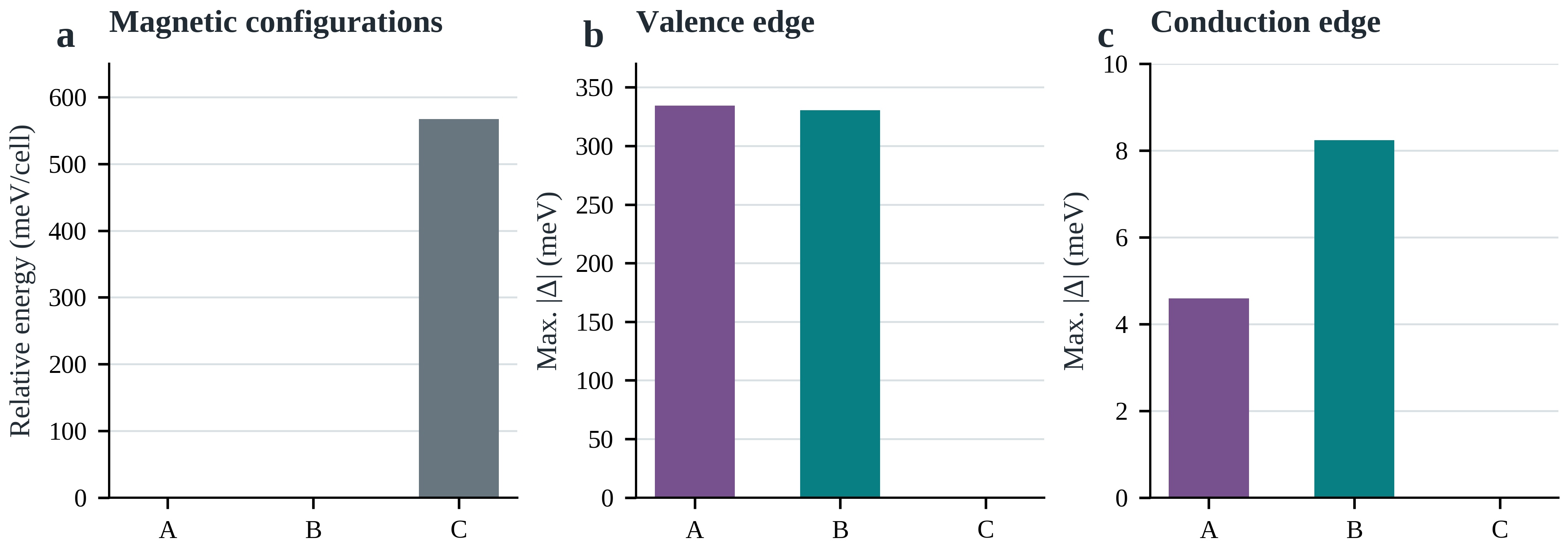}
\caption{\textbf{Bulk magnetic reference.} \textbf{a,} Relative
energies of the two N\'eel domains and configuration C.
\textbf{b,c,} Maximum absolute valence- and conduction-edge
splittings among the sampled $S^*$, $\Gamma$, and $S$ points.}
\label{fig:SI_domains}
\end{figure}

Domains A=$(+--+)$ and B=$(-++-)$ are related by magnetic reversal.
Configuration C=$(+-+-)$ is a higher-energy magnetic reference,
with vanishing splitting at the representative sampled momenta.
The splitting is predominantly a valence-band property, with
much smaller conduction-edge splittings
[Figure~\ref{fig:SI_domains}]. The fixed geometrical Fe sublattices
are $\mathcal A=\{\mathrm{Fe1},\mathrm{Fe4}\}$ and
$\mathcal B=\{\mathrm{Fe2},\mathrm{Fe3}\}$. The Fe-$3d$ sublattice
polarization and O-$2p$ fraction are evaluated from the projected
weights of the selected upper-valence state,
\begin{align}
P_{\rm sub}(n,\bk)&=\frac{W_{\mathcal A}^{d}-W_{\mathcal B}^{d}}
{W_{\mathcal A}^{d}+W_{\mathcal B}^{d}},\\
f_{\mathrm O-p}(n,\bk)&=\frac{W_{\mathrm O}^{p}}
{W_{\mathrm O}^{p}+W_{\mathcal A}^{d}+W_{\mathcal B}^{d}}.
\end{align}
The representative momenta in the bulk calculation are
$S^*=(-0.241,0.337,-0.096)$ and $S=(-1/12,1/3,-1/4)$.
The signs of the spin labels exchange under reversal while the
geometrical sublattice labels remain fixed.

\subsection{Relativistic magnetic configurations}
\begin{figure}[!htbp]
\centering
\includegraphics[width=0.94\linewidth]{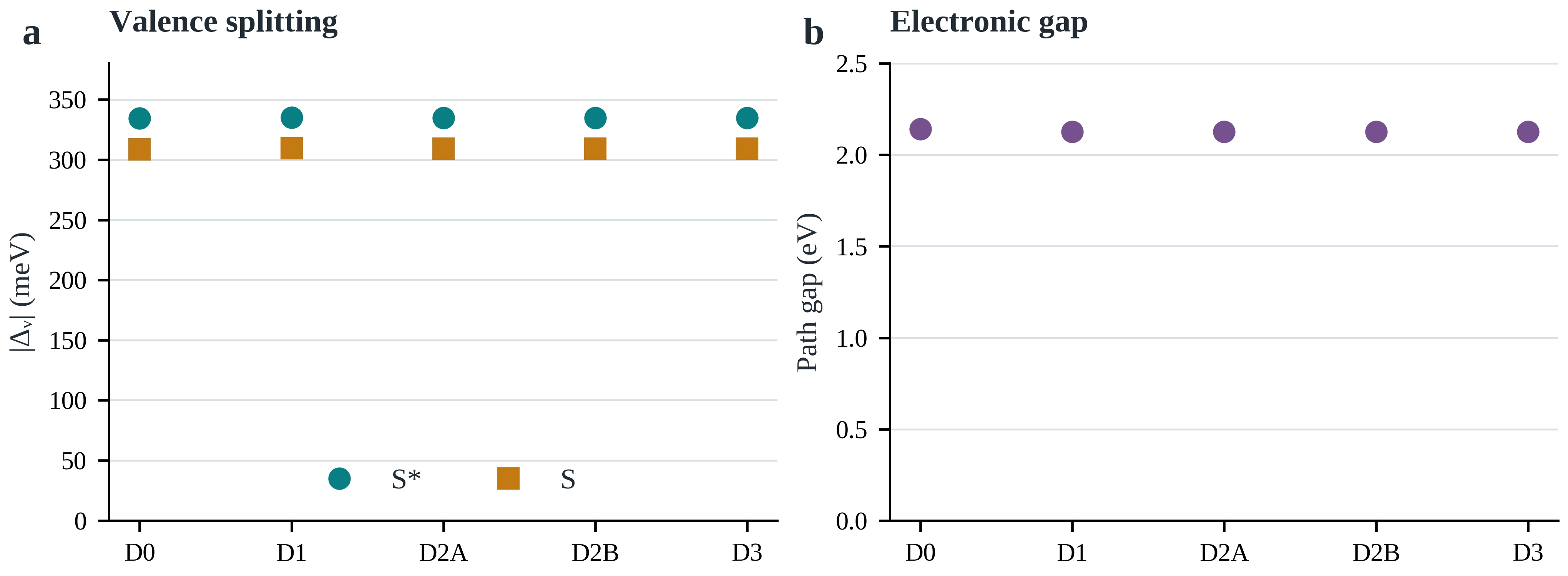}
\caption{\textbf{Bulk electronic structure across magnetic configurations.}
\textbf{a,} Absolute valence splittings at $S^*$ and $S$.
\textbf{b,} Corresponding gaps along the sampled path.}
\label{fig:SI_SOC}
\end{figure}

The Morin transition separates a compensated easy-axis state from
an easy-plane phase with weak ferromagnetic canting
\cite{Ozdemir2008,Lebrun2018}. The bulk configurations are D0
(non-SOC), D1 (SOC, easy axis), D2A and D2B (opposite compensated
easy-plane configurations), and D3 (canted easy-plane state).
The calculated D3 moment and canting angle are approximately
$0.002~\mu_{\rm B}$/Fe and $0.03^\circ$. The characteristic
valence splitting remains of order 0.3~eV across the considered
configurations [Figure~\ref{fig:SI_SOC}], consistent with its
predominantly nonrelativistic origin \cite{Verbeek2024,Xie2026}.
These are bulk electronic-structure comparisons, not calculations
of OER energetics across the Morin transition.

\subsection{Full-Brillouin-zone statistics}
\begin{figure}[!htbp]
\centering
\includegraphics[width=0.94\linewidth]{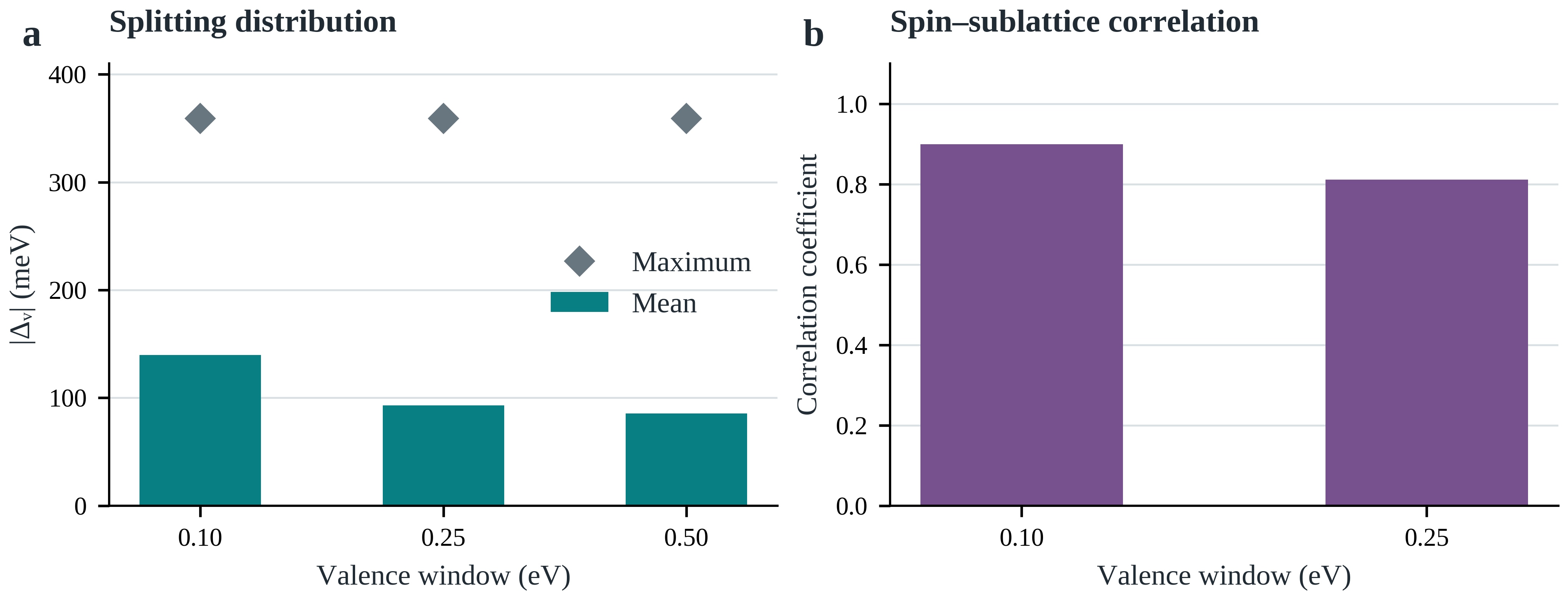}
\caption{\textbf{Complementary bulk spin statistics.}
\textbf{a,} Mean and maximum absolute valence splitting in three
energy windows below the global VBM. \textbf{b,} Correlation
between the signed splitting and Fe-$3d$ sublattice polarization
in the two narrower windows.}
\label{fig:SI_fullBZ}
\end{figure}

The valence splitting and energy distance from the global valence
maximum are defined as
\begin{align}
\Delta_v(\bk)&=E_v^\uparrow(\bk)-E_v^\downarrow(\bk),\\
\delta_v(\bk)&=E_{\rm VBM}-\max[E_v^\uparrow(\bk),E_v^\downarrow(\bk)].
\end{align}
The full mesh contains 4913 sampled momenta. Table~\ref{tab:SI_bz}
reports the phase-space populations for three near-edge windows.
The active-state selection uses $|\Delta_v|\geq0.20$~eV,
$|P_{\rm sub}|\geq0.6$, and $f_{\mathrm O-p}\geq0.6$.
The mean splittings and correlations are shown in
Figure~\ref{fig:SI_fullBZ}. The reported signs of $\Delta_v$ and
$P_{\rm sub}$ agree for the states satisfying the 20-meV splitting
threshold in the two narrower windows.
\begin{table}[!htbp]
\centering
\caption{\textbf{Near-valence-edge momentum populations.}
Fractions are relative to the complete 4913-point mesh.}
\label{tab:SI_bz}
\begin{tabular}{rrrrr}
\toprule
Window (eV) & $N$ & Edge fraction (\%) & $N_{\rm active}$ & Active fraction (\%)\\
\midrule
0.10 &1518&30.9&348&7.1\\
0.25 &4382&89.2&444&9.0\\
0.50 &4913&100.0&444&9.0\\
\bottomrule
\end{tabular}
\end{table}

\subsection{Bulk-projection facet descriptor}
\label{sec:SI_projection}
\begin{figure}[!htbp]
\centering
\includegraphics[width=0.92\linewidth]{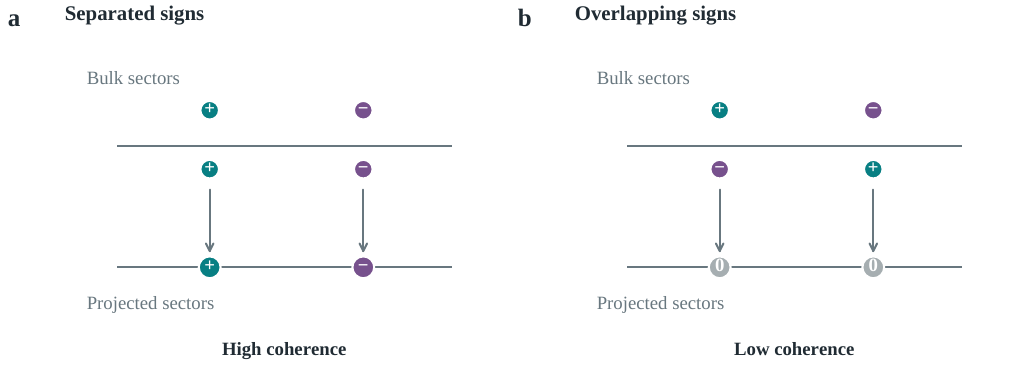}
\caption{\textbf{Projection coherence.} Schematic examples of
\textbf{a,} separated and \textbf{b,} overlapping signs of the
weighted bulk splitting at common projected momenta. The symbols
represent illustrative contributions of equal magnitude, not
calculated momentum points.}
\label{fig:scheme}
\end{figure}

Bulk momenta with a common projected surface momentum
$\bk_{\parallel}$ are grouped along the surface-normal direction.
For a chosen near-edge window, the unweighted and chemistry-weighted
coherences are
\begin{align}
C_{\rm AM}&=\frac{\sum_{\bk_\parallel}|\sum_{k_\perp}\Delta_v(\bk)|}
{\sum_{\bk}|\Delta_v(\bk)|},\\
C_{\rm chem}&=\frac{\sum_{\bk_\parallel}|\sum_{k_\perp}w(\bk)\Delta_v(\bk)|}
{\sum_{\bk}w(\bk)|\Delta_v(\bk)|},\qquad
w(\bk)=f_{\mathrm O-p}(\bk)|P_{\rm sub}(\bk)|.
\end{align}
$C_{\rm active}$ is obtained using the latter expression on the
active-state subset. The triangle inequality bounds each defined
coherence between zero and one for a nonzero denominator. The
limiting cases are illustrated in Figure~\ref{fig:scheme}.
The results for both energy windows are provided in
Table~\ref{tab:SI_facet}; the R-cut ranks first for all three
quantities. These are bulk-based screening descriptors, not
spectral weights of a terminated surface.
\begin{table}[!htbp]
\centering
\caption{\textbf{Bulk-projection coherences.} Values for the four
candidate facets in two near-VBM windows.}
\label{tab:SI_facet}
\begin{tabular}{lrrrrrr}
\toprule
&\multicolumn{3}{c}{0.10 eV}&\multicolumn{3}{c}{0.25 eV}\\
\cmidrule(lr){2-4}\cmidrule(lr){5-7}
Facet&$C_{\rm AM}$&$C_{\rm chem}$&$C_{\rm active}$&$C_{\rm AM}$&$C_{\rm chem}$&$C_{\rm active}$\\
\midrule
$(01\bar{1}2)$&0.679&0.692&0.877&0.529&0.548&0.820\\
$(0001)$&0.272&0.288&0.373&0.262&0.277&0.501\\
$(10\bar{1}0)$&0.202&0.217&0.586&0.048&0.067&0.529\\
$(11\bar{2}0)$&0.043&0.049&0.072&0.025&0.031&0.058\\
\bottomrule
\end{tabular}
\end{table}

\section{Clean-surface spin-resolved analysis}
\label{sec:SI_surface}
\begin{figure}[!htbp]
\centering
\includegraphics[width=0.95\linewidth]{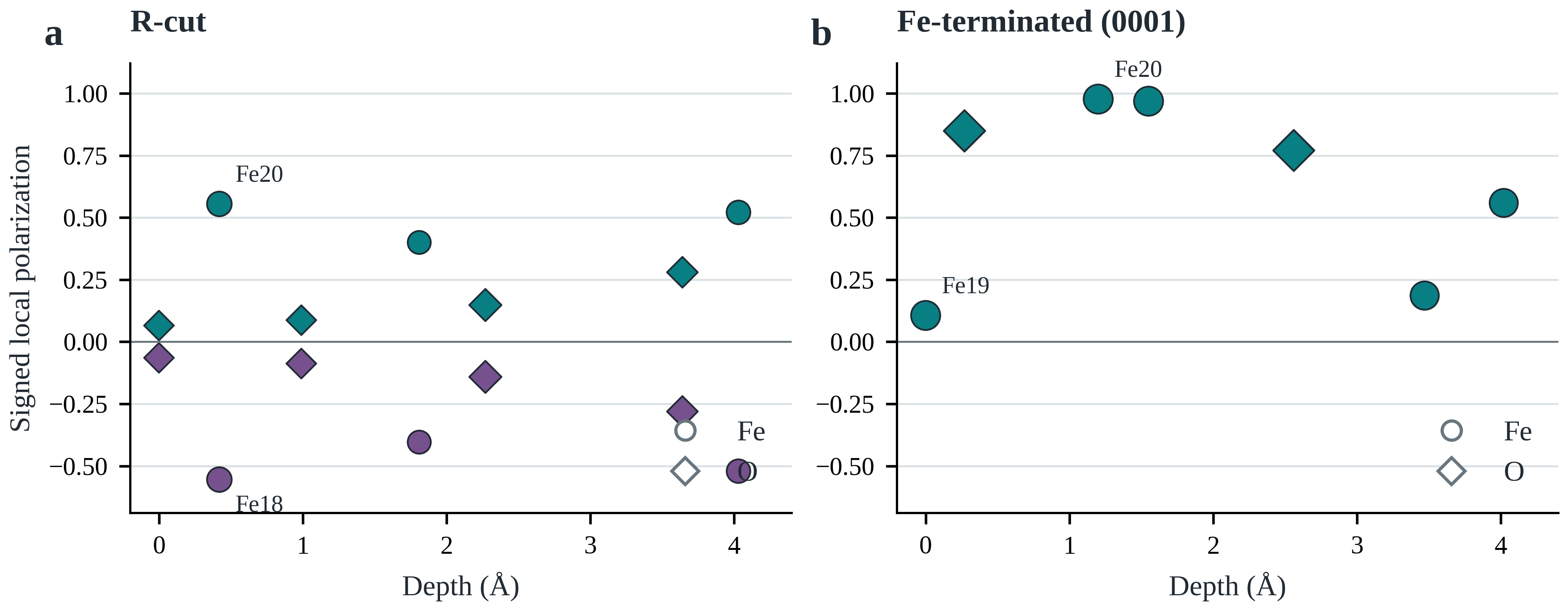}
\caption{\textbf{Depth-resolved local surface spin.}
Signed spectral polarization of Fe and O sites on \textbf{a,} the
R-cut and \textbf{b,} Fe-terminated $(0001)$. Marker area scales
with the local unsigned contrast plus a common area offset.}
\label{fig:SI_surface_depth}
\end{figure}

\begin{figure}[!htbp]
\centering
\includegraphics[width=0.82\linewidth]{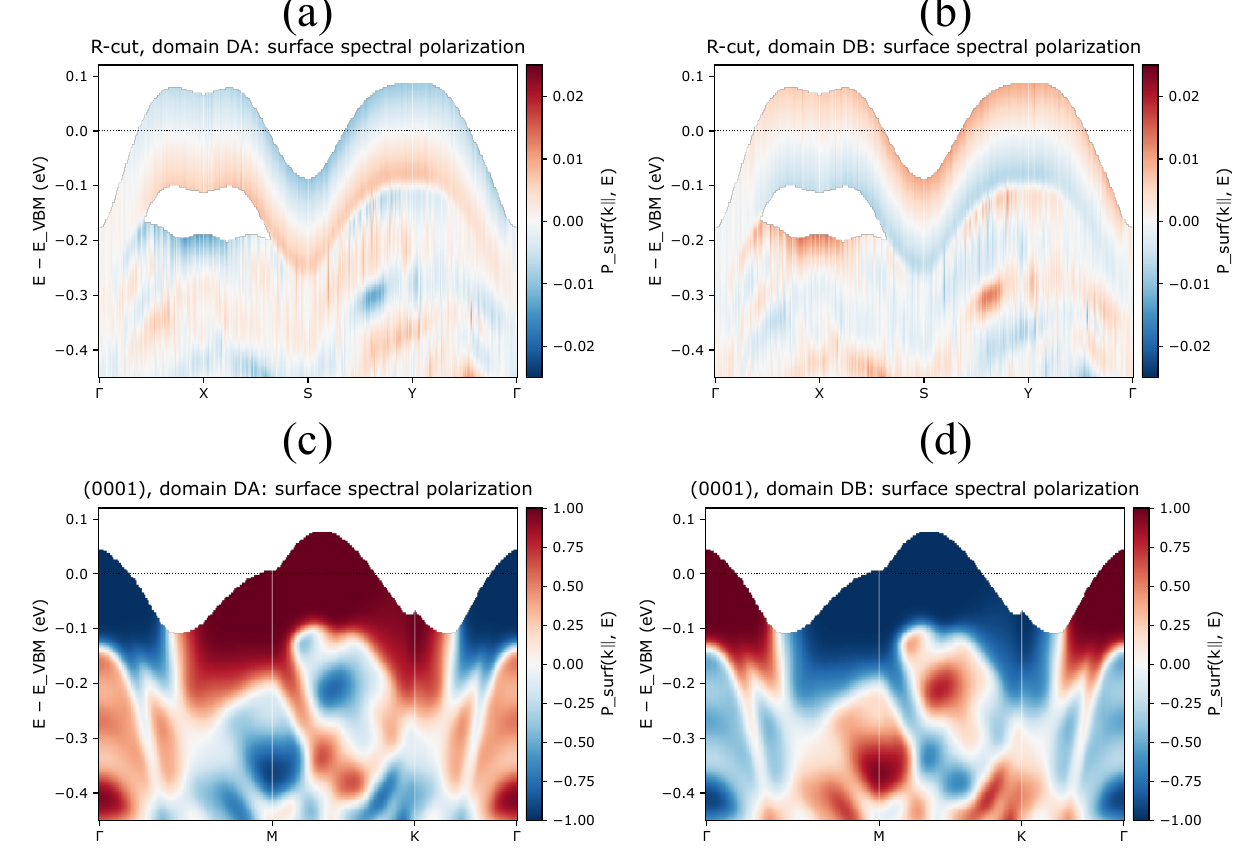}
\caption{\textbf{Momentum-resolved surface spectral polarization.}
R-cut (\textbf{a,b}) and Fe-terminated $(0001)$ (\textbf{c,d}) in
the two magnetic domains. Within each facet the two panels share
a color scale. The opposite domains exhibit reversed spin
polarization with nearly unchanged dispersion.}
\label{fig:SI_surface_spectra}
\end{figure}

The R-cut and Fe-terminated $(0001)$ surfaces correspond to
established hematite terminations \cite{Kraushofer2018,Wang1998,Stirner2018}.
The thickness dependence of their surface energies is summarized
in Table~\ref{tab:SI_surface_energy}. The 50-atom slabs are used
for the main-text surface comparison.
\begin{table}[!htbp]
\centering
\caption{\textbf{Surface energies} (J~m$^{-2}$) of stoichiometric
slabs of different thicknesses.}
\label{tab:SI_surface_energy}
\begin{tabular}{rrr}\toprule
Atoms & R-cut & $(0001)$\\\midrule
30&1.066&1.123\\40&1.048&1.121\\50&1.046&1.120\\\bottomrule
\end{tabular}
\end{table}
For region or site $i$, the projected spectral weight
$A_i^\sigma(\bk_\parallel,E)$ gives the unsigned spin contrast
and signed polarization within the selected upper-valence window
$\mathcal W$:
\begin{align}
C_{\rm spin,i}&=\frac{\sum_{\bk_\parallel}w_{\bk}\int_{\mathcal W}
|A_i^\uparrow-A_i^\downarrow|\,dE}
{\sum_{\bk_\parallel}w_{\bk}\int_{\mathcal W}(A_i^\uparrow+A_i^\downarrow)\,dE},\\
\overline P_i&=\frac{\sum_{\bk_\parallel}w_{\bk}\int_{\mathcal W}
(A_i^\uparrow-A_i^\downarrow)\,dE}
{\sum_{\bk_\parallel}w_{\bk}\int_{\mathcal W}(A_i^\uparrow+A_i^\downarrow)\,dE}.
\end{align}
The Fe-sublattice contrast is defined analogously using the spectral
weights projected onto the two geometrical Fe sublattices. The
weighted surface summaries contain 221 irreducible momenta for
each facet. Figure~\ref{fig:SI_surface_depth} shows how the local
signed polarization varies with depth. For the R-cut, opposing
signs coexist, while the Fe-terminated $(0001)$ surface exhibits a
predominantly same-sign response. These quantities describe a
restricted energy-window spectral distribution, not the integrated
magnetic moment.
The momentum-resolved surface spectral maps in
Figure~\ref{fig:SI_surface_spectra} provide complementary evidence
for the reversal of spectral spin under reversal of the magnetic
configuration. The R-cut and $(0001)$ maps use different color
ranges to resolve their respective spin contrasts. The path data
are separate from the weighted two-dimensional mesh summaries.
The stored path spectra use a 4.5~\AA{} surface-depth parameter.

\section{Local exchange and adsorbate spin}
\label{sec:SI_Ostar}
Opposite initial oxygen spin seeds give the same final sign at
each adsorption site (Table~\ref{tab:SI_seeds}). To distinguish the
local Fe contribution from the surrounding magnetic arrangement,
the moments of Fe17 and Fe19, the nearest Fe neighbors of Fe18,
were reversed at fixed Fe18--O$^*$ geometry while preserving the
Fe18 spin direction. The O$^*$ moment remains close to
$-0.31~\mu_{\rm B}$. The adsorption-energy double difference is
\begin{equation}
\Delta\Delta E_{\rm ads}=[E_B(O^*)-E_B(*)]-[E_A(O^*)-E_A(*)]
\simeq -0.021~\mathrm{eV},
\end{equation}
where A and B here denote the two neighbor-spin configurations.
The common oxygen reference cancels. The local Fe spin thus
predominantly determines the adsorbate sign in this comparison;
the surrounding magnetic order gives a modest energetic correction.
\begin{table}[!htbp]
\centering
\caption{\textbf{Oxygen spin selection.} Final PAW-sphere O$^*$
moments ($\mu_{\rm B}$) for two initial oxygen spin seeds.}
\label{tab:SI_seeds}
\begin{tabular}{lrr}\toprule
Site & Initial $-1~\mu_{\rm B}$ & Initial $+1~\mu_{\rm B}$\\\midrule
Fe18($\mathcal B$)&$-0.32$&$-0.31$\\
Fe20($\mathcal A$)&$+0.24$&$+0.24$\\\bottomrule
\end{tabular}
\end{table}

\subsection{Same-site magnetic reversal}
The Fe18--O$^*$ reversal in main Figure~3 compares identical
atomic coordinates. Its domain-A calculation used
$K_{\rm spacing}=0.30$~\AA$^{-1}$ and a target electronic tolerance
of $10^{-5}$~eV, which was not reached; the domain-B calculation
reached its reported tolerance. A separate domain-A calculation at
$K_{\rm spacing}=0.18$~\AA$^{-1}$ and $10^{-6}$~eV yields an O$^*$
moment of $-0.314~\mu_{\rm B}$ and an integrated moment of
$-7.5\times10^{-4}~\mu_{\rm B}$. The available fixed-geometry
pair supports the qualitative spin reversal; its energy
difference is not used as a precision test of energy equality.
A matched dense domain-B static is not included in the available
dataset. The equilibrium energy relation in main Figure~5 follows
from magnetic-reversal symmetry.

\begin{figure}[!htbp]
\centering
\includegraphics[width=0.84\linewidth]{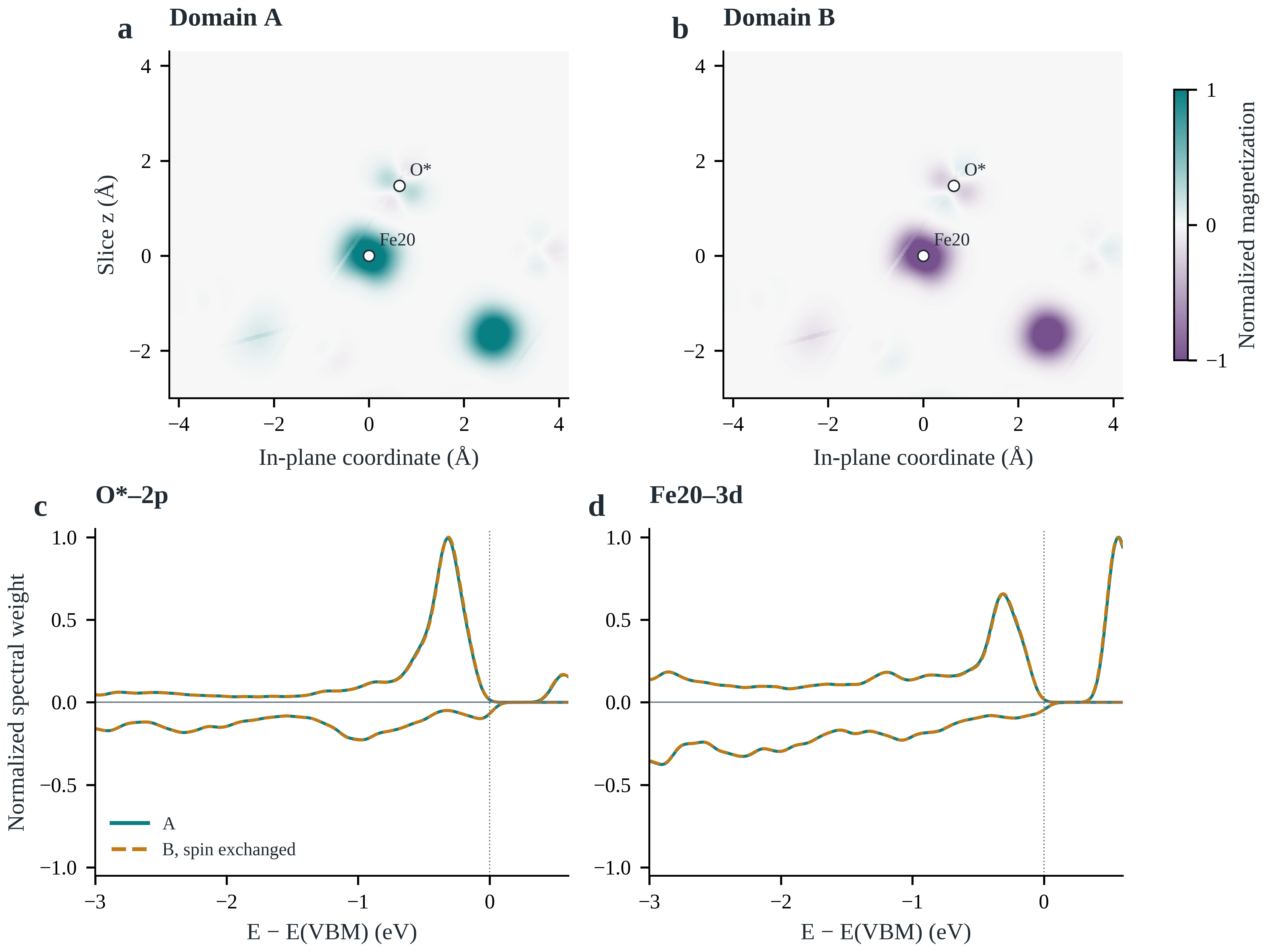}
\caption{\textbf{Same-site spin reversal at Fe20.}
\textbf{a,b,} Magnetization-density sections for the two magnetic
states at identical Fe20--O$^*$ geometry, normalized by the common
99th percentile of the absolute values in both sections.
\textbf{c,d,} O$^*$-$2p$ and Fe20-$3d$ projected spectra,
aligned to the VBM and normalized jointly for each orbital panel.
The spin labels of domain B are exchanged in the spectral plots.}
\label{fig:SI_Fe20_reverse}
\end{figure}

An independent fixed-geometry reversal at Fe20 changes the local
Fe moment from approximately $+2.60$ to $-2.61~\mu_{\rm B}$ and the
O$^*$ moment from $+0.24$ to $-0.24~\mu_{\rm B}$. The whole-cell
moment is approximately $\mp2~\mu_{\rm B}$ in the respective
magnetic states. Figure~\ref{fig:SI_Fe20_reverse} illustrates the
real-space and orbital-resolved spin reversal. Unlike the Fe18
branch, the Fe20 adsorption branch has finite integrated
magnetization.

\section{Oxygen evolution intermediates and thermodynamics}
\label{sec:SI_CHE}
\subsection{Adsorption configurations}
The H-out OH$^*$ configuration is lower in electronic energy than
the H-bound configuration by approximately 0.105~eV at both
sites. Table~\ref{tab:SI_geom} summarizes the selected adsorption
geometries and oxygen moments. The two oxygen atoms of OOH$^*$
have the same sign of spin polarization within each branch. The
Fe20--O$^*$ fixed-geometry static has a maximum residual force of
0.031~eV~\AA$^{-1}$ on movable atoms, compared with the nominal
relaxation target of 0.02~eV~\AA$^{-1}$. The integrated cell moments for the selected O$^*$ states are
nearly zero at Fe18 and approximately $-2~\mu_{\rm B}$ at Fe20.
The selected Fe20 and Fe18 O$^*$ geometries are both short bonded, but the small electronic
energy difference is not used as a precision measure of adsorption
selectivity.
\begin{table}[!htbp]
\centering
\caption{\textbf{Geometry and local oxygen moments.} Distances
in \AA; PAW-sphere moments in $\mu_{\rm B}$.}
\label{tab:SI_geom}
\begin{tabular}{llrrrr}\toprule
State&Site&$d_{\rm Fe-O}$&$d_{\rm O-O}$&$m_{\rm O,prox}$&$m_{\rm O,dist}$\\\midrule
OH$^*$&Fe18&1.827&--&$-0.245$&--\\
&Fe20&1.826&--&$+0.244$&--\\
O$^*$&Fe18&1.622&--&$-0.314$&--\\
&Fe20&1.611&--&$+0.239$&--\\
OOH$^*$&Fe18&2.065&1.389&$-0.431$&$-0.177$\\
&Fe20&2.057&1.392&$+0.430$&$+0.174$\\\bottomrule
\end{tabular}
\end{table}

\subsection{Molecular and vibrational contributions}
The molecular reference uses calculated internal-mode ZPEs and gas-phase
entropies from the NIST Chemistry WebBook \cite{NISTWebBook}.
Liquid water is represented through the gas-phase chemical potential
at its saturation vapor pressure at 298.15~K
($p_{\rm sat}\simeq0.0313$~bar) \cite{Rossmeisl2007OER,NISTWebBook}.
The molecular corrections are
\begin{align}
G(\mathrm H_2)&=E(\mathrm H_2)+\mathrm{ZPE}_{\mathrm H_2}-TS_{\mathrm H_2},\\
G(\mathrm H_2O)&=E(\mathrm H_2O)+\mathrm{ZPE}_{\mathrm H_2O}-TS_{\mathrm H_2O}
+k_BT\ln(p_{\rm sat}/p^\circ),
\end{align}
where $p^\circ=1$~bar. The adopted numerical values are listed
in Table~\ref{tab:thermo}. A common adsorbate correction is used
for each intermediate at both sites; independent site-specific
vibrational free-energy differences are not evaluated. Two
imaginary OOH$^*$ partial-Hessian modes (94 and 186~cm$^{-1}$ in
magnitude) are excluded from the ZPE. Consequently, the local-minimum
character of this configuration is not established by the available
Hessian. The thermodynamic profiles are estimates for selected
configurations rather than a fully relaxed finite-temperature pathway.
\begin{table}[!htbp]
\centering
\caption{\textbf{Thermochemical reference values} at 298.15~K (eV).
The adsorbate entries give common ZPE corrections.}
\label{tab:thermo}
\begin{tabular}{lrrrr}\toprule
Species & $E_{\rm DFT}$ & ZPE & $TS$ & $G$\\\midrule
H$_2$&$-6.77324$&0.26887&0.40382&$-6.90818$\\
H$_2$O&$-14.23301$&0.56756&0.58353&$-14.33799$\\
OH$^*$&--&0.34602&--&--\\
O$^*$&--&0.07164&--&--\\
OOH$^*$&--&0.43564&--&--\\\bottomrule
\end{tabular}
\end{table}

\subsection{Computational hydrogen electrode}
At pH~0 and $U=0$~V the associative sequence is
\begin{align}
*+\mathrm{H_2O}&\rightarrow\mathrm{OH}^*+\mathrm H^++e^-,\\
\mathrm{OH}^*&\rightarrow\mathrm O^*+\mathrm H^++e^-,\\
\mathrm O^*+\mathrm{H_2O}&\rightarrow\mathrm{OOH}^*+\mathrm H^++e^-,\\
\mathrm{OOH}^*&\rightarrow *+\mathrm O_2+\mathrm H^++e^-.
\end{align}
Using the CHE chemical potential \cite{Norskov2004CHE,Rossmeisl2007OER},
\begin{align}
\Delta G_1(0)&=G(\mathrm{OH}^*)-G(*)-G(\mathrm{H_2O})+\tfrac12G(\mathrm H_2),\\
\Delta G_2(0)&=G(\mathrm O^*)-G(\mathrm{OH}^*)+\tfrac12G(\mathrm H_2),\\
\Delta G_3(0)&=G(\mathrm{OOH}^*)-G(\mathrm O^*)-G(\mathrm{H_2O})+\tfrac12G(\mathrm H_2),\\
\Delta G_4(0)&=4.92~\mathrm{eV}-\Delta G_1(0)-\Delta G_2(0)-\Delta G_3(0).
\end{align}
The potential dependence at pH~0 is $\Delta G_j(U)=\Delta G_j(0)-eU$
for each one-electron step. The limiting potential and nominal
overpotential are $U_{\rm L}=\max_j\Delta G_j(0)/e$ and
$\eta=U_{\rm L}-1.23~\mathrm V$. The selected electronic energies
and resulting step free energies are listed in
Tables~\ref{tab:SI_electronic} and \ref{tab:SI_steps}.
The potential-determining step is OH$^*\rightarrow$O$^*$ for both
sites. Using real-mode harmonic free-energy corrections instead of
ZPE alone gives the same step, with nominal overpotentials of
0.96 and 1.02~V. No explicit solvent, coverage evolution,
constant-potential relaxation, or kinetic barriers are included.
\begin{table}[!htbp]
\centering
\caption{\textbf{Electronic energies used in the CHE profiles} (eV).}
\label{tab:SI_electronic}
\begin{tabular}{lrr}\toprule
State&Fe18($\mathcal B$)&Fe20($\mathcal A$)\\\midrule
Clean slab&$-339.53870$&$-339.53870$\\
OH$^*$&$-349.04445$&$-349.04434$\\
O$^*$&$-343.14715$&$-343.08924$\\
OOH$^*$&$-353.37627$&$-353.38129$\\\bottomrule
\end{tabular}
\end{table}
\begin{table}[!htbp]
\centering
\caption{\textbf{Reaction free energies at zero potential and
thermodynamic limiting potentials.} Energies in eV; potentials in V.}
\label{tab:SI_steps}
\begin{tabular}{lrr}\toprule
Quantity&Fe18($\mathcal B$)&Fe20($\mathcal A$)\\\midrule
$\Delta G_1$&1.724&1.724\\
$\Delta G_2$&2.169&2.227\\
$\Delta G_3$&1.019&0.956\\
$\Delta G_4$&0.008&0.013\\
$U_{\rm L}$&2.169&2.227\\
$\eta$&0.939&0.997\\\bottomrule
\end{tabular}
\end{table}

\section{Supplementary Note 1: Symmetry-constrained local chemisorption model}
\label{sec:SI_model}

At fixed chemical coordinate $q$ and adsorption site $i$, the phenomenological functional for intermediate $X$ is
\begin{equation}
\mathcal F_X(q,m;P_i)=V_X(q)+\frac{a_X(q)}{2}m^2+\frac{b_X(q)}{4}m^4-\lambda_X(q)P_i m.
\label{eq:model_SI}
\end{equation}
The signed spin coordinate $m$ and the local spectral polarization $P_i$ are odd under time reversal, whereas $q$ is even. In the absence of a fixed time-reversal-odd perturbation, reversal of the complete magnetic configuration implies
\begin{equation}
\mathcal F_X(q,m;P_i)=\mathcal F_X(q,-m;-P_i).
\end{equation}
For a unique minimum this immediately yields $m_X^*(-P_i)=-m_X^*(P_i)$ and $\mathcal F_{X,\min}(-P_i)=\mathcal F_{X,\min}(P_i)$. For multiple minima, time reversal maps the set of minima onto its spin-reversed counterpart; the equality of the global minimum energies still holds. These statements also hold after minimizing over the same allowed time-reversal-even chemical coordinates in both domains.

For $a_X>0$ and $b_X\geq0$, the model has a unique minimum at fixed $q$. Suppressing the $q$ and $X$ indices, its stationarity equation is
\begin{equation}
a m^*+b(m^*)^3=\lambda P_i.
\end{equation}
Expanding the solution about $P_i=0$ gives
\begin{equation}
m^*=\frac{\lambda}{a}P_i-\frac{b\lambda^3}{a^4}P_i^3+\mathcal O(P_i^5).
\end{equation}
Using the stationarity condition to eliminate $\lambda P_i$ in the functional gives
\begin{equation}
\mathcal F_{\min}-V=-\frac{a}{2}(m^*)^2-\frac{3b}{4}(m^*)^4
=-\frac{\lambda^2}{2a}P_i^2+\frac{b\lambda^4}{4a^4}P_i^4+\mathcal O(P_i^6).
\end{equation}
Thus odd spin and even energy responses persist beyond the linear-response limit. The weak-response series assumes a stable zero-spin reference and is not required for the exact reversal symmetry. The main Figure 5 model curves are obtained by solving the cubic stationarity equation with dimensionless $a=b=\lambda=1$; the curves are illustrative rather than a fit to first-principles data.

For distinct sites, the allowed functional takes the form
\begin{equation}
\mathcal F_{X,i}(q,m;P_i)=V_{X,i}(q)+\frac{a_{X,i}(q)}{2}m^2+\frac{b_{X,i}(q)}{4}m^4-\lambda_{X,i}(q)P_i m.
\end{equation}
Opposite $P_i$ values at distinct sites do not, by themselves, imply equal minimized energies. Differences in the chemical background or in the spin-response coefficients can contribute to the site-dependent energy offset. In main Figure 5(c), only $V_{X,i}$ is shifted to illustrate this possibility; the observed DFT offsets are not decomposed into model parameters.

For an ideal ensemble sampling a single adsorption-site family with moments $\pm m_0$ in opposite domains, equal coverage and probe sensitivity give
\begin{equation}
\langle m\rangle=f m_0-(1-f)m_0=(2f-1)m_0.
\end{equation}
The domain-averaged spin vanishes at $f=1/2$. This expression assumes a linear, additive spin-sensitive observable with equal weighting of the two domains. For several inequivalent site families, the measured mean also depends on the relative site populations and their response weights; compensating local channels may then cancel even within one domain.

\bibliography{references}